\pdfoutput=1
\documentclass[sigconf,nonacm]{acmart}
\AtBeginDocument{%
  }

\usepackage{float}
\usepackage{subcaption}
\usepackage{enumitem}
\usepackage{mathtools}
\usepackage{xspace}
\usepackage{tikz}
\usepackage{listings}
\usetikzlibrary{arrows.meta,fit}

\newsavebox{\buildScalingPanel}
\newsavebox{\lindpScalingPanel}
\newsavebox{\lindpScalingTablePanel}

\usepackage[ruled,linesnumbered]{algorithm2e}

\SetCommentSty{mycommfont}

\begin{document}

\title{Optimal Optimization of Optimal Joins}

\author{Zheng Luo}
\affiliation{%
 \institution{UCLA}
  \city{Los Angeles}
  \country{USA}}
\email{luo@cs.ucla.edu}
\orcid{https://orcid.org/0009-0009-2641-8388}

\author{Wim Van den Broeck}
\affiliation{%
  \institution{University of Bergen}
  \city{Bergen}
  \country{Norway}}
\email{wim.broeck@uib.no}
\orcid{https://orcid.org/0000-0002-5305-7348}

\author{Sean Hoffmeister}
\affiliation{%
 \institution{UCLA}
  \city{Los Angeles}
  \country{USA}}
\email{seanhoffy@g.ucla.edu}

\author{Yisu Remy Wang}
\affiliation{%
  \institution{UCLA}
  \city{Los Angeles}
  \country{USA}}
\email{remywang@cs.ucla.edu}
\orcid{https://orcid.org/0000-0002-6887-9395}

\ccsdesc[500]{Information systems~Join algorithms}
\ccsdesc[500]{Information systems~Query optimization}

\keywords{semi-join, predicate transfer, join trees, Bloom filters, query optimization}

\newcommand{\dist}{\delta}
\newcommand{\allJTs}{\mathcal{T}}
\newcommand{\parent}{parent}
\newcommand{\children}{children}

\newcommand{\hyp}{H}
\newcommand{\rel}{r}
\newcommand{\T}{\tau}
\newcommand{\R}{R}
\newcommand{\X}{X}
\newcommand{\x}{x}
\newcommand{\E}{\mathcal{E}}
\newcommand{\size}{size}

\newcommand{\sys}{\textsf{ESP}\xspace}

\newtheorem{observation}[theorem]{Observation}

\begin{abstract}
There has been renewed interest in instance-optimal join algorithms for acyclic queries, as well as efforts to make them more practical. Execution of these algorithms is typically guided by a {\em join tree}. A query may have many different join trees, and any of them guarantees the optimal asymptotic complexity, yet choosing a good tree remains crucial for practical performance. In this paper, we present $O_3$, a linear-time algorithm that constructs an optimal join tree for any $\alpha$-acyclic query.
We implement $O_3$, its helper algorithms and the techniques to handle outer joins as the Efficient Semi-join Planner (ESP) in DuckDB while keeping the downstream executors as-is.\footnote{The source code is available at \url{https://github.com/ucla-repl/o3}.}
Our experiments compare ESP and standalone $O_3$ with prior algorithms on standard benchmarks containing small queries, as well as synthetic ones spanning millions of relations.
ESP speeds up query optimization by
orders of magnitude on the large queries,
and standalone $O_3$ plans million-relation queries within one second.
On the small queries, ESP shows no regression against the baselines in the end-to-end time comprising optimization and execution.

\end{abstract}

\maketitle

\section{Introduction}\label{sec:intro}

Joins play a central role in relational databases.
On one hand, joins enable expressive queries that combine
 information from different tables.
 On the other, their evaluation is costly
 and often dominates query execution.
To mitigate this cost, query optimizers implement
 sophisticated join ordering algorithms
 to derive effective execution plans.
Unfortunately, as there are exponentially many join orders over multiple tables,
 such algorithms quickly become intractable over large queries.
In practice, database systems fall back to heuristics when
 the query size passes a threshold.
Recent research has turned to {\em instance-optimal} join algorithms as a more robust alternative~\cite{DBLP:conf/icdt/KoutrisVWWY26}.
In particular, these algorithms run in linear time
 over the combined size of query input and output,
 for a large class of join queries.
They are therefore immune to the asymptotic explosion
 suffered by traditional join algorithms under a suboptimal plan.
The execution of instance-optimal joins is typically guided by
 a data structure called the {\em join tree} that differs from
 the operator tree used by traditional binary joins.
Although any join tree guarantees the optimal complexity,
 choosing a good tree remains critical for practical performance~\cite{qiao2026vldb}.
Compared to the well-studied join ordering problem for binary joins,
 relatively little is known about the optimization of join trees
 for instance-optimal algorithms.

Another recent trend is the emergence of very large join queries.
For example, queries found in Amazon Redshift, SAP HANA, and
 BI applications can span thousands of input tables~\cite{DBLP:journals/pvldb/RenenHPVDNLSKK24, 10.14778/1687553.1687572, DBLP:conf/btw/May0L17}.
This has prompted researchers to push join ordering algorithms towards unprecedented scales~\cite{DBLP:conf/btw/BirlerS025, DBLP:conf/sigmod/NeumannR18}.
However, in order to handle these gigantic queries,
 the optimization algorithms can only afford to consider
 a small fraction of the query plan space.
This means the produced join plan provides little to no guarantee
 of optimality among all possible plans,
 and it is unclear if the resulting plan can even be executed.

In this paper, we propose $O_3$, an optimal algorithm for optimizing
 instance-optimal joins.
As the name suggests, our algorithm enjoys optimality in three dimensions.
First, the algorithm runs in {\em linear time} over the size
 of the input query, which is the best asymptotic complexity achievable.
Second, the produced query plan is a join tree to be supplied to an instance-optimal join
 algorithm, guaranteeing linear-time query execution.
The last dimension of optimality concerns practical query performance.
As we will discuss in detail later, instance-optimal joins
 perform better when larger tables are placed close to the root of the
 join tree. Intuitively, the join tree
 is processed bottom-up from leaves to root, so placing smaller tables
 at the leaves will filter out non-joining tuples earlier.
$O_3$ produces a join tree that follows this strategy optimally:
 it greedily pushes large relations as high as possible.
In particular, it matches the output of a previous algorithm running in quadratic time over the query size~\cite{zhao2025debunking,qiao2026vldb}.
Overall, $O_3$ allows us to scale query optimization {\em linearly}
 over the query size, making it possible to optimize joins over
 millions of tables for the first time.

Another advantage of $O_3$ is its simplicity. The algorithm
 adds a single sorting step to a classic join tree construction algorithm due to Tarjan and Yannakakis~\cite{TarjanMCS1984}.
This has allowed us to implement $O_3$ both as a standalone C++ program and as a module integrated into the query optimizer of DuckDB~\cite{raasveldt2019duckdb}.
 We call the resulting planner \sys{} (Efficient Semi-join Planner).
For the latter, we design a log-linear-time algorithm
 to further optimize the join tree by {\em deepening} it,
 and develop techniques to handle outer joins.
Although implementing $O_3$ is straightforward,
 proving the algorithm correct requires intricate analysis.
We provide a high-level sketch of correctness in Section~\ref{sec:sms}
 and defer the detailed proof to the Appendix.

To evaluate the effectiveness of $O_3$, we compare it with two state-of-the-art optimization algorithms, RPT+~\cite{qiao2026vldb} and Adaptive LinDP (ALinDP)~\cite{DBLP:conf/btw/BirlerS025}.
We run the algorithms over a range of real-world benchmarks
including TPC-H~\cite{tpch}, the Join Order Benchmark~\cite{DBLP:journals/pvldb/LeisGMBK015}, and SQLStorm~\cite{schmidt2025sqlstorm},
 as well as synthetic queries joining up to 10 million tables~\cite{DBLP:conf/sigmod/NeumannR18,DBLP:conf/btw/BirlerS025}.
The results show that $O_3$ speeds up query optimization by orders of magnitude on the large queries, while matching the end-to-end time of the baselines on the small ones, where execution time dominates.

\begin{figure*}[t]
\begin{subfigure}[b]{0.45\textwidth}
  \centering
  \resizebox{.9\linewidth}{!}{%
\definecolor{hyvisC0}{HTML}{14171c}
\begin{tikzpicture}
  \draw[hyvisC0, line width=0.8pt] (18.5,-7.45) -- (14,-7.45) arc[start angle=90, end angle=270, radius=0.55] -- (18.5,-8.55) arc[start angle=-90, end angle=90, radius=0.55] -- cycle;
  \draw[hyvisC0, line width=0.8pt] (14.35,-8) -- (14.35,-5.5) arc[start angle=0, end angle=180, radius=0.35] -- (13.65,-8) arc[start angle=-180, end angle=0, radius=0.35] -- cycle;
  \node[text=hyvisC0, rotate=90] at (13.9,-6.283) {Votes, 90k};
  \draw[hyvisC0, line width=0.8pt] (17.539,-7.052) -- (15.764,-8.852) arc[start angle=135.401, end angle=315.401, radius=1.35] -- (19.461,-8.948) arc[start angle=-44.599, end angle=135.401, radius=1.35] -- cycle;
  \draw[hyvisC0, line width=0.8pt] (18.5,-8.75) -- (23,-8.75) arc[start angle=-90, end angle=90, radius=0.75] -- (18.5,-7.25) arc[start angle=90, end angle=270, radius=0.75] -- cycle;
  \draw[hyvisC0, line width=0.8pt] (17.727,-8.851) -- (19.902,-10.826) arc[start angle=-132.241, end angle=47.759, radius=1.15] -- (19.273,-7.149) arc[start angle=47.759, end angle=227.759, radius=1.15] -- cycle;
  \draw[hyvisC0, line width=0.8pt] (19.138,-7.296) -- (17.013,-5.371) arc[start angle=47.827, end angle=227.827, radius=0.95] -- (17.862,-8.704) arc[start angle=-132.173, end angle=47.827, radius=0.95] -- cycle;
  \draw[hyvisC0, line width=0.8pt] (19.612,-9.08) -- (21.337,-7.305) arc[start angle=-44.182, end angle=135.818, radius=1.55] -- (17.388,-6.92) arc[start angle=135.818, end angle=315.818, radius=1.55] -- cycle;
  \draw[hyvisC0, line width=0.8pt] (22.65,-8) -- (22.65,-11) arc[start angle=-180, end angle=0, radius=0.35] -- (23.35,-8) arc[start angle=0, end angle=180, radius=0.35] -- cycle;
  \node[text=hyvisC0, rotate=-90] at (23.1,-9.967) {PostTypes, 7};
  \fill (18.5,-8) circle[radius=0.15];
  \fill (14,-8) circle[radius=0.15];
  \fill (23,-8) circle[radius=0.15];
  \node at (15.3,-7.825) {Posts-1};
  \node at (15.375,-8.325) {250k};
  \node at (18.525,-8.325) {$y$};
  \node at (23.025,-8.4) {$z$};
  \node at (14.475,-8.3) {$x$};
  \node at (20.55,-9.625) {Comments};
  \node at (20.65,-10.3) {350k};
  \node at (16.7,-9.6) {Badges};
  \node at (16.725,-10.15) {400k};
  \node at (20.425,-5.8) {PostHistory};
  \node at (20.4,-6.55) {850k};
  \node at (16.575,-6.05) {Users};
  \node at (16.625,-6.65) {270k};
  \node at (21.775,-7.85) {Posts-2};
  \node at (21.775,-8.375) {250k+1};
\end{tikzpicture}
}
\end{subfigure}
\qquad
\begin{subfigure}[b]{0.4\textwidth}
  \centering
  \resizebox{\linewidth}{!}{%
\begin{tikzpicture}[
    relnode/.style={draw,rounded corners=2pt,fill=white,inner sep=2.5pt,
                    align=center,font=\small},
    cliq/.style={draw=black!75,line width=0.6pt},
    pend/.style={draw=black!75,line width=0.8pt},
    keylbl/.style={font=\scriptsize\itshape,fill=white,inner sep=1pt}]

  \node[relnode] (Users)  at (0,1.68)    {{\itshape Users}\\[-1pt]{\scriptsize 270k}};
  \node[relnode] (Posts2) at (1.5,1)  {{\itshape Posts-2}\\[-1pt]{\scriptsize 250k$+1$}};
  \node[relnode] (PHist)  at (1.5,-0.5) {{\itshape PostHistory}\\[-1pt]{\scriptsize 850k}};
  \node[relnode] (Comm)   at (0,-1.32)   {{\itshape Comments}\\[-1pt]{\scriptsize 350k}};
  \node[relnode] (Badges) at (-1.49,-0.5){{\itshape Badges}\\[-1pt]{\scriptsize 400k}};
  \node[relnode] (Posts1) at (-1.49,1) {{\itshape Posts-1}\\[-1pt]{\scriptsize 250k}};
  \node[relnode] (Votes)  at (-2.75,1.68) {{\itshape Votes}\\[-1pt]{\scriptsize 90k}};
  \node[relnode] (PTypes) at (2.88,1.68)  {{\itshape PostTypes}\\[-1pt]{\scriptsize 7}};

  \draw[cliq] (Users)--(Posts2)  (Users)--(PHist)  (Users)--(Comm)
              (Users)--(Badges)  (Users)--(Posts1)
              (Posts2)--(PHist)  (Posts2)--(Comm)  (Posts2)--(Badges)
              (Posts2)--(Posts1)
              (PHist)--(Comm)    (PHist)--(Badges) (PHist)--(Posts1)
              (Comm)--(Badges)   (Comm)--(Posts1)
              (Badges)--(Posts1);
  \draw[pend] (Posts1)--(Votes);
  \draw[pend] (Posts2)--(PTypes);
\end{tikzpicture}}
\end{subfigure}

\vspace{1em}

\begin{subfigure}{\linewidth}
\begin{lstlisting}
SELECT * FROM PostHistory PH, Users U, Badges B, Comments C, Posts1 P1, Posts2 P2, Votes V, PostTypes PT
        WHERE V.x=P1.x AND P1.y=U.y AND U.y=P2.y AND P2.y=PH.y AND P2.y=B.y AND P2.y=C.y AND P2.z=PT.z
\end{lstlisting}
\end{subfigure}
\caption{Simplified version of SQLStorm query \texttt{8635} (bottom), its hypergraph (top-left), and join graph (top-right).}\label{fig:ex:sql}
\Description{Hypergraph and graph representation of SQLStorm query 8635.}
\end{figure*}

In summary, our contributions are:
\begin{itemize}[leftmargin=*]
  \item $O_3$, a linear-time join tree optimization algorithm for $\alpha$-acyclic queries (Algorithm~\ref{algo:o3} in Section~\ref{sec:sms}).

  \item A log-linear-time deepening algorithm to further optimize the join tree and techniques to handle outer joins (Sections~\ref{sec:deepening} and~\ref{sec:outerjoins}).

  \item Implementation and experimental evaluation of $O_3$,
  comparing it to RPT+ and ALinDP on a range of
  real-world and synthetic benchmarks, showing orders-of-magnitude faster optimization of large queries and no regression in the end-to-end time of small ones (Section~\ref{sec:evaluation}).
\end{itemize}
\section{Related Work}
Join ordering algorithms typically implement some form of
 dynamic programming to explore the plan space~\cite{DBLP:conf/sigmod/MoerkotteN08}.
However, as finding the optimal join order is NP-hard~\cite{DBLP:journals/tods/IbarakiK84},
 exact algorithms can only handle small queries.
Although there is a vast literature of such algorithms,
 practical systems quickly fall back to heuristics after
 a small constant threshold.
An in-progress textbook by Moerkotte~\cite{moerkotte2026building} provides an extensive
 survey of traditional join ordering algorithms.
In the following, we focus on two lines of research most relevant to
 our work: algorithms for optimizing instance-optimal joins,
 as well as scalable (sub-exponential) join ordering algorithms.

Instance-optimal joins are attractive thanks to their strong guarantees
 on asymptotic complexity.
In particular, such algorithms run in linear time in the input and output size
 for any query plan,
 given that the join query is {\em $\alpha$-acyclic}~\cite{DBLP:journals/jacm/BernsteinC81, DBLP:journals/tods/BernsteinGWRR81, DBLP:conf/vldb/Yannakakis81}.
Nevertheless, these algorithms still benefit from a good query plan.
As we will explain in Section~\ref{sec:prelim}, instance-optimal joins
 place stronger restrictions on the join plan to guarantee optimality.
These restrictions turn out to also help query optimization,
 as they narrow down the space of valid join plans~\cite{DBLP:journals/pacmmod/WangCDYLL25}.
Luo et al.~\cite{luo_et_al:LIPIcs.ICDT.2026.17} proposed an algorithm to
 enumerate all join trees for an $\alpha$-acyclic
 query with linear preprocessing and constant delay.
However, exhaustive enumeration is not practical as
 there can still be an exponential number of
 join trees for certain queries.
To this end, Jiang et al.~\cite{10.1145/3802117} proposed an
 algorithm to find the optimal join tree in polynomial time, by using a compact data structure
 to represent the set of all join trees
 for a query.
Since optimal algorithms are less sensitive to plan quality,
 researchers have also found it effective to optimize for {\em proxies}
 of the query cost.
For example, a line of work under the name of (Robust) Predicate Transfer (RPT+) proposed quadratic-time algorithms for join tree construction by greedily
 placing larger tables towards the root~\cite{yang_predicate_2024, zhao2025debunking, qiao2026vldb}.
Our algorithm targets the same optimization objective as this line of work.
In fact, we will prove our algorithm produces exactly the same join tree
 as LargestRoot, albeit running in linear time.
RPT+ extends LargestRoot into $\mathrm{LargestRoot}^+$, which additionally
 derives a second, deep tree for its bottom-up forward pass.
 Our deepening algorithm (Section~\ref{sec:deepening}) plays that role in our planner.
Kalumin and Deshpande~\cite{11113225} plan many-to-many joins exhaustively or greedily
 under a cost model covering factorization, semi-join reduction, and bitvector filters,
 on up to 20 relations.
 We instead optimize a proxy in linear time to scale to millions.

Instance-optimal joins have also reached commercial systems
 in the guise of bitmap filtering.
Zhao et al.~\cite{zhao_i_2026} show that the bitmap pre-filtering,
 pull-based execution, and Cascades optimizer of Microsoft SQL Server
 together can generate instance-optimal plans.
The predicate transfer line of work~\cite{yang_predicate_2024, zhao2025debunking, qiao2026vldb}
 likewise realizes the semi-join passes of Yannakakis' algorithm with Bloom filters.
Our focus is on semi-join ordering, which plans how the filters flow.
This planning layer is orthogonal to how the semi-joins are executed,
 and to the storage layout, such as compressed column stores.
Koutris et al.~\cite{DBLP:conf/icdt/KoutrisVWWY26} survey
 these execution strategies of Yannakakis' algorithm in practice.

For traditional join algorithms, tractable query optimization requires
 restricting the search space.
A popular approach is {\em linearization},
 in which case the optimizer only considers left- or right-deep linear
 join plans.
This reduces join ordering to finding the optimal {\em permutation}
 of the input tables.
The classic IKKBZ algorithm finds the optimal linearization
 in quadratic time for {\em acyclic} queries~\cite{DBLP:conf/vldb/KrishnamurthyBZ86, DBLP:journals/tods/IbarakiK84}.
However, their notion of acyclicity is much more restricted
 than the aforementioned $\alpha$-acyclicity.
An analysis by Luo et al.~\cite{luo_et_al:LIPIcs.ICDT.2026.17} over thousands of real-world
 SQL queries found that nearly all are $\alpha$-acyclic.
In contrast, IKKBZ guarantees optimality only if the join clauses
 form a tree, where each clause is mapped to an edge between
 the joined tables.
This restriction excludes queries in which the same join attribute is
shared by three or more relations, a common occurrence in SQL queries.
Linearization also provides no guarantee on the asymptotic performance
 when the resulting query plan is executed.
In Section~\ref{sec:evaluation} we compare $O_3$ with ALinDP~\cite{DBLP:conf/btw/BirlerS025, DBLP:conf/sigmod/NeumannR18},
 a recent linearized join ordering algorithm,
 and show that $O_3$ outperforms the latter in optimization time by several orders of magnitude
 while guaranteeing instance-optimality of join execution.

\section{Preliminaries}\label{sec:prelim}

We will first focus on inner joins in this paper,
 then generalize to other types of joins in Section~\ref{sec:outerjoins}.
Without loss of generality, we assume natural join queries where tables join on their common attributes.\footnote{Any inner join query is equivalent to a natural join query after renaming.}
A natural join query can be represented with a hypergraph,
 where each vertex corresponds to an attribute,
 and each hyperedge corresponds to a relation.
For example, Figure~\ref{fig:ex:sql} shows a simplified
 version of query \texttt{8635} from the SQLStorm dataset~\cite{schmidt2025sqlstorm},
 along with its {\em hypergraph} representation showing only
 the join attributes.
Following the literature, we will identify a relation
 with its hyperedge and use them interchangeably
 in the rest of this paper.
The figure also shows the {\em join graph} for the same query,
 where each node is a table, and an edge connects a pair of
 tables that join. Note that there are more edges than join
 clauses in the SQL query, because transitive joins are also included.
A query is {\em $\alpha$-acyclic} if there exists a join tree,
defined as follows:
\begin{definition}\label{def:join-tree}
A {\em join tree} for a natural join query is a tree whose nodes
are the input relations,
 and for every attribute $x$, the nodes containing $x$ form
 a connected subtree.
\end{definition}
\begin{figure}[t]
  \centering
  \resizebox{0.8\linewidth}{!}{%
\begin{tikzpicture}[
    relnode/.style={draw,rounded corners=2pt,fill=white,inner sep=2.5pt,
                    align=center,font=\small},
    root/.style={relnode,line width=1pt},
    tedge/.style={draw=black!75,line width=0.7pt},
    keylbl/.style={font=\scriptsize\itshape,fill=white,inner sep=1pt}]

  \node[root]    (PHist)  at (0,3)      {{\itshape PostHistory}\\[-1pt]{\scriptsize 850k}};
  \node[relnode] (Badges) at (-2.6,1.6) {{\itshape Badges}\\[-1pt]{\scriptsize 400k}};
  \node[relnode] (Comm)   at (-1.2,1.6) {{\itshape Comments}\\[-1pt]{\scriptsize 350k}};
  \node[relnode] (Users)  at (0,1.6)    {{\itshape Users}\\[-1pt]{\scriptsize 270k}};
  \node[relnode] (Posts1) at (1.1,1.6)  {{\itshape Posts-1}\\[-1pt]{\scriptsize 250k}};
  \node[relnode] (Posts2) at (2.2,1.6)  {{\itshape Posts-2}\\[-1pt]{\scriptsize 250k$+1$}};
  \node[relnode] (Votes)  at (1.1,.6) {{\itshape Votes}\\[-1pt]{\scriptsize 90k}};
  \node[relnode] (PTypes) at (2.2,.6) {{\itshape PostTypes}\\[-1pt]{\scriptsize 7}};

  \draw[tedge] (PHist)--(Badges.north);  \draw[tedge] (PHist)--(Comm.north);
  \draw[tedge] (PHist)--(Users.north);   \draw[tedge] (PHist)--(Posts1.north);
  \draw[tedge] (PHist)--(Posts2.north);
  \draw[tedge] (Posts1)--(Votes);
  \draw[tedge] (Posts2)--(PTypes);
\end{tikzpicture}
}
  \caption{Join tree produced by $O_3$ for
  SQLStorm \texttt{8635}.
  }
  \label{fig:sms_tree_8635}
  \Description{}
\end{figure}
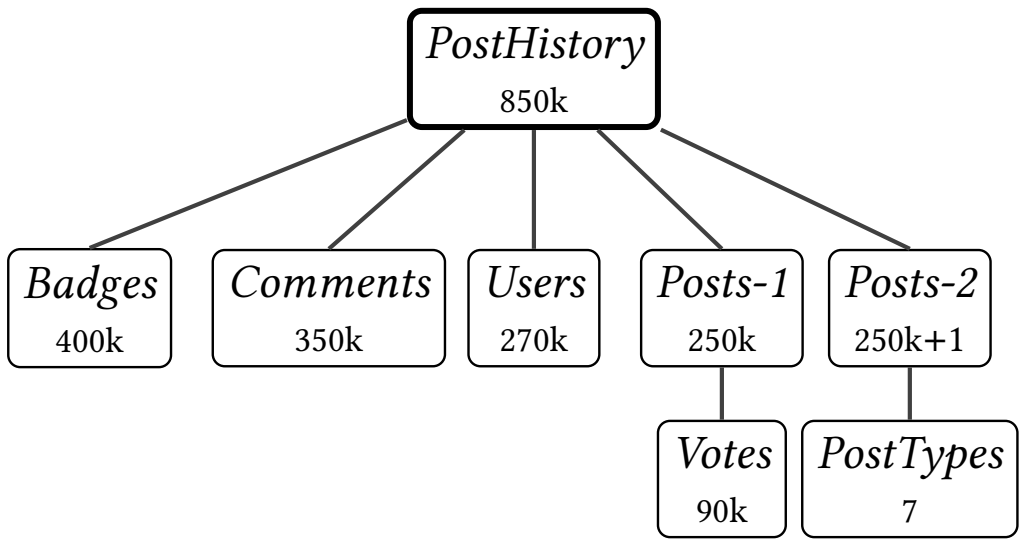
The requirement that every attribute induces a connected subtree
 is known as the {\em running intersection property} (RIP).
Note that although the query plans commonly used
 by traditional binary joins are also called
 join trees, they have the relations at the {\em leaves},
 and the internal nodes are join operators.
In this paper, we will only use the term {\em join tree}
 in the sense of Definition~\ref{def:join-tree}.
Figure~\ref{fig:sms_tree_8635} shows a join tree for our example query above. The following classic result gives rise to efficient join tree construction algorithms:
\begin{theorem}[Maier~\cite{maier1983theory}]
Every join tree of an $\alpha$-acyclic hypergraph is a maximum spanning tree of the {\em weighted join graph}, and vice versa,
where each edge in the join graph is weighted by the number of join attributes along that edge.
\end{theorem}
This result suggests we can construct a join tree by finding a maximum spanning tree of the join graph, for which there are many well-known algorithms like Prim's~\cite{prim1957shortest} and Kruskal's~\cite{kruskal1956shortest}. However, as the join graph can be quadratically large in the size of the query, this approach has a worst-case complexity of $O(n^2)$.
An algorithm called Maximum Cardinality Search (MCS) by Tarjan and Yannakakis~\cite{TarjanMCS1984} constructs a join tree for any $\alpha$-acyclic query in linear time in the query size.
MCS can be seen as emulating Prim's algorithm for maximum spanning trees, albeit operating directly over the query hypergraph.
This algorithm forms the basis of our join tree optimization algorithm $O_3$. However, as $O_3$ only uses MCS as a black box, it is not necessary to know the details of MCS to understand or even to implement $O_3$. We therefore defer a more in-depth description of MCS to Section~\ref{sec:sms}.

A join tree also serves as a query plan, guiding the execution
 of instance-optimal join algorithms.
These algorithms are typically variants of Yannakakis' algorithm~\cite{DBLP:conf/vldb/Yannakakis81, DBLP:journals/jacm/BernsteinC81},
 which processes a join tree in three passes:
 the first pass traverses the join tree bottom-up,
 replacing each relation with the semi-join with its children.
 The second pass traverses the tree top-down,
 semi-join-reducing each child with its parent.
 The final pass joins the reduced relations to produce the output.
Because each semi-join takes time linear in the size of the tables,
 the first two passes run in linear time in the input size.
 Once these passes remove all non-joining tuples,
 the final join pass runs in time linear in the output size.\footnote{Strictly speaking, the final join pass must follow a {\em monotonic} ordering, which always exists for $\alpha$-acyclic queries.}
The overall run time of the algorithm is linear in the combined size of the input and output.

\begin{figure}[t]
  \centering
  \resizebox{0.8\linewidth}{!}{%
\begin{tikzpicture}[
    relnode/.style={draw,rounded corners=2pt,fill=white,inner sep=2.5pt,
                    align=center,font=\small},
    root/.style={relnode,line width=1pt},
    tedge/.style={draw=black!75,line width=0.7pt},
    keylbl/.style={font=\scriptsize\itshape,fill=white,inner sep=1pt}]

  \node[relnode]    (PHist)  at (0,3)      {{\itshape PostHistory}\\[-1pt]{\scriptsize 850k}};
  \node[relnode] (Badges) at (-5.19,2.99) {{\itshape Badges}\\[-1pt]{\scriptsize 400k}};
  \node[relnode] (Comm)   at (-3.79,2.99) {{\itshape Comments}\\[-1pt]{\scriptsize 350k}};
  \node[relnode] (Users)  at (-2.59,3)    {{\itshape Users}\\[-1pt]{\scriptsize 270k}};
  \node[relnode] (Posts1) at (-1.49,2.99)  {{\itshape Posts-1}\\[-1pt]{\scriptsize 250k}};
  \node[relnode] (Posts2) at (-3.02,4)  {{\itshape Posts-2}\\[-1pt]{\scriptsize 250k$+1$}};
  \node[relnode] (Votes)  at (-1.5,2.18) {{\itshape Votes}\\[-1pt]{\scriptsize 90k}};
  \node[root] (PTypes) at (-3.02,4.82) {{\itshape PostTypes}\\[-1pt]{\scriptsize 7}};

  \draw[tedge] (Posts2)--(Badges.north);  \draw[tedge] (Posts2)--(Comm.north);
  \draw[tedge] (Posts2)--(Users.north);   \draw[tedge] (Posts2)--(Posts1.north);
  \draw[tedge] (PHist.north)--(Posts2);
  \draw[tedge] (Posts1)--(Votes);
  \draw[tedge] (Posts2)--(PTypes);
\end{tikzpicture}}
  \caption{Another join tree for SQLStorm \texttt{8635}.}
  \label{fig:badtree}
  \Description{}
\end{figure}
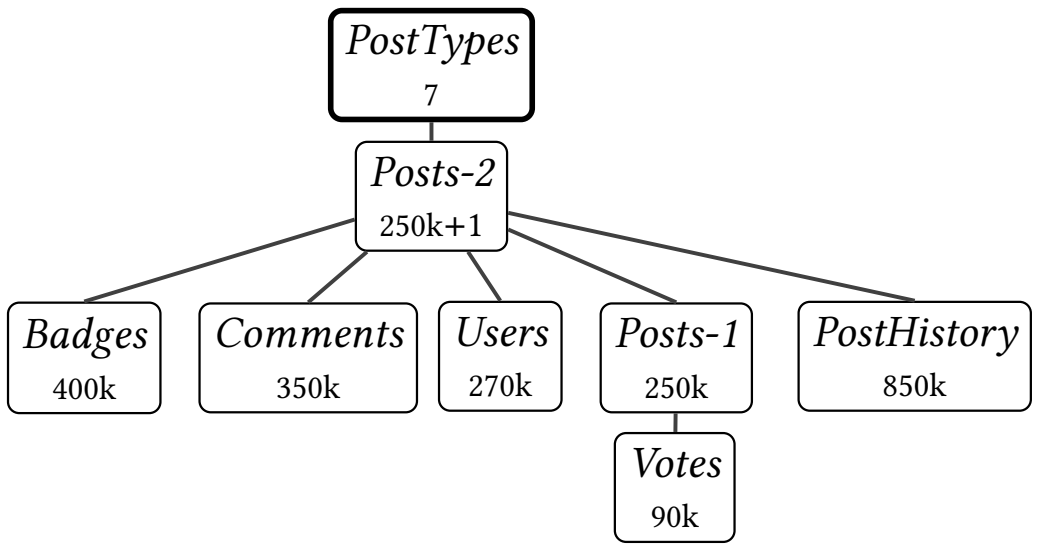

Although instance-optimal algorithms guarantee linear-time
 execution for any arbitrary join tree,
 choosing a good tree remains critical for performance.
For example, using the join tree in Figure~\ref{fig:sms_tree_8635},
 the first pass of semi-join reduction starts by building
 hash tables for the leaf relations, totaling 1.1M rows.
The biggest PostHistory table is only visited after
 all its children have been reduced.
In contrast, the join tree in Figure~\ref{fig:badtree} places
 larger tables towards the leaves.
Building hash tables for the leaves would therefore immediately
 incur 2M insertions into hash tables.

The above example motivates a strategy for constructing join trees by placing smaller tables closer to the leaves. Intuitively, joining with small tables is cheap and tends to be selective, so starting with them removes non-joining tuples early on. Building on this idea, Zhao et al.~\cite{zhao2025debunking} proposed the LargestRoot algorithm that constructs a join tree by greedily placing larger relations towards the root. Their algorithm requires computing the query join graph, leading to an overall complexity of $O(n^2)$.
\section{\texorpdfstring{The $O_3$ Algorithm}{The O3 Algorithm}}\label{sec:sms}

We introduced two join tree construction algorithms
in Section~\ref{sec:prelim} with complementary strengths:
the MCS algorithm runs in linear time but does not consider
the cost of the join tree.
On the other hand, the LargestRoot algorithm produces an efficient join tree,
but runs in quadratic time.
Our algorithm, $O_3$, combines the best of both worlds.
 It runs in linear time, and produces the same join tree as LargestRoot.
In fact, $O_3$ is almost embarrassingly simple:
 it sorts the input tables according to their size,
 then directly passes the sorted tables to MCS.
As both radix sort and MCS take linear time, $O_3$ runs in
 linear time overall.
Radix sort suffices as table sizes must be integers.
 If a base table is filtered by predicates,
 it is also harmless to round the cardinality estimate
 to the nearest integer.
In our implementation, the sizes are DuckDB's cardinality estimates
 after base-table filtering, so that small and selective relations are placed
 at the leaves, where they filter early.
 At run time, the semi-join executor further adjusts Bloom-filter creation
 to the observed selectivities (Section~\ref{sec:implementation}).

To understand why $O_3$ reproduces the correct result,
 however, requires more intricate analysis.
The key insight behind $O_3$ is as follows:
if the MCS algorithm maintains table ordering throughout its execution, then we only need to sort the tables by their size,
{\em once and for all}, at the beginning.
Unfortunately, it is not so easy: as we will show, MCS can indeed perturb the original table order.
However, it maintains all {\em important} relative table orderings that can affect the shape of the final join tree.
In other words, the order between two tables can only be affected if their relative ordering is irrelevant to the output.

\begin{algorithm}[t]
\caption{Optimal join tree optimization ($O_3$)}\label{algo:o3}
    \DontPrintSemicolon
    \KwIn{$\alpha$-acyclic hypergraph $\hyp$ with vertices $X$ and edges $R$}
    \KwOut{Join tree $\T_\rel$}

    Radix sort $R$ by table size \label{line:sort}

    Initialize $\#marked: int \to Queue\{R\}$ and $f: X \to [R]$ \label{line:init}

    \For{$\rel \in R$}
    { \label{line:init-loop}
        \For{$\x \in \rel$}
        {
            $f(\x).push(\rel)$
        }
        $\#marked[0].enqueue(\rel)$
    }

    $top \gets 0$ \label{line:init-top}

    \While{$\#marked$ is not empty}
    {\label{line:main-loop}
        $\rel \gets \#marked[top].dequeue()$ \label{line:dq}

        \For{$\x \in \rel$}
        {

            \For{$\rel' \in f(\x)$ s.t. $ \rel' \neq \rel$}
            {\label{line:neighbor}
                $\rel' \gets \rel' \setminus \{\x\}$

                $\parent(\rel') \gets \rel$

                promote $\rel'$ in $\#marked$
            }
        }

        $top \gets top + 1$ \label{line:update-top}

        \While{$top \geq 0$ and $\#marked[top]$ is empty}
        {
            $top \gets top - 1$
        }\label{line:done-top}

        $\T_\rel \gets \T_\rel \cup \{(\rel, \parent(\rel))\}$ (if $parent(\rel)$ is not null) \label{line:commit}

    }
    \Return{$\T_\rel$} \label{line:end}
\end{algorithm}

To demonstrate the above, we begin with a closer look at MCS.
Algorithm~\ref{algo:o3} shows the pseudocode of $O_3$,
 where the first line sorts the input tables by size,
 and the remaining lines implement MCS.
Our formulation differs from the original one
 by Tarjan and Yannakakis~\cite{TarjanMCS1984} in two ways.
First, the original presentation is rather low-level and arcane,
 as it works by tracking a set of integers and mappings among them.
The integers are used in various proofs, but only a subset
 of them are relevant for constructing join trees.
Second, as the original algorithm concerns generating an arbitrary
 join tree, it stores attributes and relations in {\em sets},
 which are not guaranteed to preserve ordering.
Our reformulation presents MCS in a more understandable way,
 and also spells out the concrete data structures,
 like queues and lists,
 used to enforce important ordering invariants.
We hope this fresh perspective on MCS can be
 independently useful for modern implementations of the algorithm.

Let us now follow the execution of Algorithm~\ref{algo:o3} using the
 example query from Figure~\ref{fig:ex:sql}.
We start by sorting the input relations by their size (line~\ref{line:sort}).
This results in the ordering of the 8 relations as shown in Figure~\ref{fig:o3eg:exec}.
Next, we initialize two mappings, $\#marked$ and $f$ (line~\ref{line:init}).
$\#marked$ will be dynamically updated throughout the algorithm,
 and tracks how many attributes have been marked in each relation.
 In particular, it maps an integer $n$ to a queue of
 relations with $n$ marked attributes.
$f$ maps each attribute $x$ to a list of relations containing $x$.
The loop on line~\ref{line:init-loop} populates the mappings by iterating
 over the sorted relations.
For each relation $\rel$, we iterate over its attributes
 and map every attribute $x$ to $\rel$.
Because we iterate over the sorted $R$ in order,
 this will also ensure the list of relations at $f(x)$
 remains sorted, for all $x$.
In addition, every relation is pushed onto the queue at $\#marked[0]$,
 because no attributes have been marked so far.
The bottom of Figure~\ref{fig:o3eg:exec} shows how $f$ maps $x$, $y$, and $z$
 to the input relations, which are stored in sorted order at $\#marked[0]$.
Right after the loop, we set $top$ to $0$ on line~\ref{line:init-top}.
$top$ tracks a {\em watermark} indicating the highest non-empty bucket
 in $\#marked$, i.e., the largest $i$ such that $\#marked[i]$ is not empty.

The main loop of the algorithm on line~\ref{line:main-loop}
 runs until $\#marked$ becomes empty.
In each iteration,
 we first dequeue a relation $\rel$ from the top of $\#marked$ (line~\ref{line:dq}).
Such a relation has the largest number of marked attributes
 among the remaining relations.
Then, for each attribute $x$ in $\rel$,
 we iterate over every relation $\rel'$ containing $x$, except for $\rel$ itself.
For each $\rel'$, we first {\em mark} $x$ by removing it from $\rel'$, which
 ensures every attribute is only marked once.
Then, we set $\rel$ to be the {\em tentative} parent of $\rel'$.
Finally, we {\em promote} $\rel'$ in $\#marked$, by moving $\rel'$
 from its current bucket into the one above.\footnote{To ensure promotion runs in constant time,
 one can implement queues with a doubly linked list, or arrays with bit masks for better locality.}
After all attributes in $\rel$ are processed,
 lines~\ref{line:update-top}--\ref{line:done-top} update the watermark, $top$.
We first increment $top$ by 1, then decrement it until $\#marked[top]$ is non-empty.\footnote{Maintaining the watermark runs in amortized constant time.}
Finally, at line~\ref{line:commit}, we commit the tentative parent of $\rel$ to the join tree,
 if it has one.

\begin{figure}
    \centering
\begin{subfigure}{\linewidth}
    \centering
\begin{tikzpicture}
  \node[draw=none] (node1) at (3.1,-0.25) {$x$};
  \node[draw=none] (node9) at (0.8,-0.25) {$y
$};
  \node[draw=none] (node10) at (4.31,-0.25) {$z$};
  \node[draw=none] (node2) at (-1.42,0.8) {|PH|};
  \node[draw=none] (node20) at (-0.85,0.8) {>};
  \node[draw=none] (node26) at (4.15,0.8) {>};
  \node[draw=none] (node21) at (0,0.8) {>};
  \node[draw=none] (node22) at (0.8,0.8) {>};
  \node[draw=none] (node23) at (1.57,0.8) {>};
  \node[draw=none] (node24) at (2.44,0.8) {>};
  \node[draw=none] (node3) at (-0.4,0.8) {|B|};
  \node[draw=none] (node4) at (0.4,0.8) {|C|};
  \node[draw=none] (node5) at (1.21,0.8) {|U|};
  \node[draw=none] (node6) at (2,0.8) {|P2|};
  \node[draw=none] (node7) at (2.86,0.8) {|P1|};
  \node[draw=none] (node8) at (3.72,0.8) {|V|};
  \node[draw=none, name=node11] (node11) at (4.64,0.79) {|PT|};
  \draw[arrows=-Stealth] (node1.north) -- (node7.south);
  \draw[arrows=-Stealth] (node1.north) -- (node8.south);
  \draw[arrows=-Stealth] (node9.north) -- (node2.south);
  \draw[arrows=-Stealth] (node9.north) -- (node3.south);
  \draw[arrows=-Stealth] (node9.north) -- (node4.south);
  \draw[arrows=-Stealth] (node9.north) -- (node5.south);
  \draw[arrows=-Stealth] (node9.north) -- (node6.south);
  \draw[arrows=-Stealth] (node9.north) -- (node7.south);
  \draw[arrows=-Stealth] (node10.north) -- (node6.south);
  \draw[arrows=-Stealth] (node10.north) -- (node11.south);
  \node[draw=none] at (-2.75,0.83) {0 marked };
  \node[draw=none] at (-2.75,1.73) {1 marked };
  \node[draw=none] at (-2.75,2.66) {complete };
  \draw[dotted] (-1.67,1.73) -- (5,1.73);
  \draw[dotted] (-1.67,2.66) -- (5.02,2.66);
  \draw[arrows=Circle->] (node2.north) -- (-1.42,2.66);
  \node[draw=none, text=black] at (-1.2,2.35) {1};
  \node[draw=none, text=gray] at (-0.22,2.35) {2};
  \node[draw=none, text=gray] (node19) at (0.59,2.35) {3};
  \node[draw=none, text=black] (node12) at (-0.19,1.32) {1};
  \node[draw=none, text=black] (node13) at (0.62,1.3) {1};
  \draw[->] (node3.north) -- (-0.4,1.73);
  \draw[gray, arrows=Circle->] (-0.4,1.73) -- (-0.4,2.66);
  \draw[gray, arrows=Circle->] (3.72,1.74) -- (3.72,2.67);
  \draw[gray, arrows=Circle->] (4.64,1.72) -- (4.64,2.65);
  \draw[gray, arrows=Circle->] (0.4,1.73) -- (0.4,2.66);
  \draw[->] (node4.north) -- (0.4,1.73);
  \draw[->] (node5.north) -- (1.21,1.73);
  \draw[->] (node6.north) -- (2,1.73);
  \draw[->] (node7.north) -- (2.86,1.73);
  \node[draw=none, text=black] (node14) at (1.43,1.31) {1};
  \node[draw=none, text=black] (node17) at (2.22,1.3) {1};
  \node[draw=none, text=black] (node15) at (3.09,1.3) {1};
  \draw[gray, arrows=Circle->] (1.21,1.73) -- (1.21,2.66);
  \draw[red, arrows=Circle->] (2,1.73) -- (2,2.66);
  \draw[red, arrows=Circle->] (2.86,1.75) -- (2.86,2.67);
  \node[draw=none, text=gray] at (1.4,2.35) {4};
  \node[draw=none, text=gray] at (3.91,2.35) {7};
  \node[draw=none, text=gray] at (4.85,2.34) {8};
  \node[draw=none, text=red] at (2.17,2.35) {5};
  \node[draw=none, text=red] at (3.07,2.35) {6};
  \node[draw=none, text=red] (node16) at (3.55,1.7) {5};
  \node[draw=none, text=red] (node18) at (4.85,1.7) {6};
  \draw[->, red] (node11.north) -- (3.72,1.72);
  \draw[->, red] (node8.north) -- (4.64,1.7);

  \node[draw=none] (node25) at (3.31,0.8) {>};
\end{tikzpicture}
    \caption{Execution of $O_3$ on SQLStorm \texttt{8635}}
    \label{fig:o3eg:exec}
\end{subfigure}

\medskip

\begin{subfigure}{\linewidth}
    \centering
  {
  \setlength{\tabcolsep}{0.9em}
  \begin{tabular}{|c|c|c|}
    \hline
    after iter. & $\#marked[0]$ & $\#marked[1]$ \\
    \hline
    0 & $[PH, B, C, U, P2, P1, V, PT]$ & $[\,]$ \\
    1 & $[V, PT]$ & $[B, C, U, P2, P1]$ \\
    5 & $[V]$     & $[P1, \textcolor{red}{PT}]$ \\
    6 & $[\,]$    & $[PT, \textcolor{red}{V}]$ \\
    \hline
  \end{tabular}}
    \caption{Snapshots of $\#marked[\cdot]$ after iterations 0, 1, 5, and 6}
    \label{fig:o3eg:queues}
\end{subfigure}

    \caption{$O_3$ on SQLStorm \texttt{8635}.
    In (a), rows ``0 marked'' and ``1 marked'' are $\#marked[0]$ and $\#marked[1]$,
    and each number is the iteration that moves a relation up.
    In (b), queue fronts are at the left.
    Out-of-order promotions are in \textcolor{red}{red}.}
    \label{fig:o3eg}
    \Description{}
\end{figure}

The arrows in Figure~\ref{fig:o3eg:exec} visualize the movement of the relations during execution,
 and Figure~\ref{fig:o3eg:queues} shows snapshots of both queues.
In the first iteration, the largest table $PH$ is picked as $\rel$.
It shares the attribute $y$ with $B$, $C$, $U$, $P2$, and $P1$,
 all of which are promoted to $\#marked[1]$.
Because these 5 relations are stored in sorted order in $f(y)$,
 they are promoted in order,
 and remain sorted in $\#marked[1]$.
The two remaining relations in $\#marked[0]$, $V$ and $PT$, also stay sorted.
After this, the watermark $top$ is updated to record $\#marked[1]$ as the top non-empty bucket.
Because $PH$ has no parent, the join tree remains empty,
 and $PH$ will eventually become the root.
In the next iteration, we pop the first relation from the queue $\#marked[1]$,
 which is $B$.
Because $B$ shares no other attributes with other relations, we skip the loop on line~\ref{line:neighbor},
 and $top$ also stays in place.
At the end of this second iteration, $B$ is attached as a child to $PH$.
Iterations 3 and 4 are similarly uneventful:
 each of $C$ and $U$ becomes a child of $PH$,
 and nothing else changes.
Iteration 5 is critical.
This time, $P2$ is dequeued as $\rel$.
As $P2$ shares the attribute $z$ with $PT$,
 the latter is promoted to $\#marked[1]$.
This appears dangerous, as $|V|$ is larger than $|PT|$,
 yet $V$ has not been promoted.
Indeed, the next iteration (6) dequeues
 $P1$, which shares $x$ with $V$,
 and this promotes $V$ to $\#marked[1]$ {\em after} $PT$.
At this point, $PT$ and $V$ are out of order in the queue (Figure~\ref{fig:o3eg:queues}),
 and the smaller $PT$ will be added first into the join tree.
However, the disorder turns out to be inconsequential:
 as Figure~\ref{fig:sms_tree_8635} shows, $V$ and $PT$ are each
 attached to different parents, so inserting either one first
 will result in the same join tree.

The above example shows that, although MCS may permute
 relations out of order,
 it only does so when the ordering does not affect the final output.
Revisiting the example, we see that the ordering of $V$ and $PT$
 is not relevant because they do not share any common attributes.
In general, we can prove that the ordering between two relations is
 important only if they share exactly the same set of attributes
 with already-marked relations.

Following the formal treatment in the Appendix, the results below are stated in terms of hyperedges and vertices, which are precisely the relations and attributes of the query.
In the Lemma below, a \textit{partial MCS sequence} $\sigma'$ is a sequence of hyperedges following the processing order of a (partial) MCS execution, while a \textit{candidate} refers to any hyperedge in $\#marked[i]$ where $i$ is the index of the highest non-empty bucket. Moreover, $\rho(h)$ denotes the set of vertices of an unprocessed hyperedge $h$ that have already been marked, while $\mathcal{T}_{\sigma'}$ is the set of join trees obtainable from completions of the partial execution $\sigma'$.\footnote{Note that MCS (lines~\ref{line:init} to~\ref{line:end} of Algorithm~\ref{algo:o3}) omits the initial radix sort of line~\ref{line:sort} and therefore can produce different join trees depending on the initial order of the input hyperedges at line~\ref{line:init}.} (A detailed proof of Lemma~\ref{Lem:cand_sep_sketch} together with a rigorous technical treatment of the MCS, $\mathrm{LargestRoot}$, and $O_3$ algorithms is provided in Appendix~\ref{App:Proofs}.)

 \begin{lemma}[Candidate independence]\label{Lem:cand_sep_sketch}
Let $\sigma'$ be a partial MCS sequence for $\alpha$-acyclic hypergraph $H$ and let hyperedge $h$ be a candidate of $\sigma'$.
For any unprocessed hyperedge $h'$ such that $\rho(h') \nsubseteq \rho(h)$,

\begin{enumerate}[label=\roman*.]
    \item\label{CanSepLemP1Sketch} $h$ and $h'$ do not share an unmarked vertex;
    \item\label{CanSepLemP2Sketch} $h$ and $h'$ are in different branches of $\tau$, for any $\tau \in \mathcal{T}_{\sigma'}$.
\end{enumerate}
\end{lemma}
\begin{proof}[Proof sketch]
    For Point~(\ref{CanSepLemP1Sketch}), notice that since $\rho(h') \nsubseteq \rho(h)$, each of $h$ and $h'$ contains a vertex, $x_{h}$ and $x_{h'}$ respectively, that is not contained in the other. Supposing for contradiction that $h'$ and $h$ do share an unmarked vertex $x$ after the processing of hyperedges in $\sigma'$, the proof proceeds case by case, showing that any resulting join tree will violate the running intersection property with respect to $x_{h}$ or $x_{h'}$ if $h'$ and $h$ enjoy an ancestor-descendant relationship, and violate the assumption that vertex $x$ is unmarked if $h'$ and $h$ are in different branches.

    For Point~(\ref{CanSepLemP2Sketch}), the proof proceeds similarly, since any resulting join tree where $h$ and $h'$ enjoy an ancestor-descendant relationship would again violate the running intersection property with respect to vertices $x_{h}$ or $x_{h'}$.
\end{proof}

Notice that hyperedge $h'$ in the above lemma may itself be a candidate and so in particular Lemma~\ref{Lem:cand_sep_sketch} holds for all pairs of candidates where $\rho(h') \neq \rho(h)$. The candidates of a partial MCS execution can therefore be partitioned into classes $C_1, \ldots, C_k$ according to their sets of marked vertices, where
\[
h_1, h_2 \in C_j
\Longleftrightarrow
\rho(h_1) = \rho(h_2).
\]
Lemma~\ref{Lem:cand_sep_sketch} shows that processing a candidate belonging to class $C_j$ cannot promote a candidate outside of $C_j$. We show in subsequent observations (Lemma~\ref{lem:BlockPartition} and Corollary~\ref{cor:block}) that the remaining unprocessed hyperedges of a partial execution $\sigma'$ can be similarly partitioned into \textit{blocks} $D_1,\ldots, D_k$ ($C_j \subseteq D_j$) and a residual block $D_0$ (containing no current candidates), where a hyperedge belonging to block $D_j$ can only be promoted upon the processing of a hyperedge within block $D_j$. Consequently, only the relative processing order of hyperedges within a block can affect the final tree structure. \looseness=-1

Algorithm~\ref{algo:o3} is guaranteed to keep this relative
ordering intact, because relations are promoted in the order they are stored in $f$,
as demonstrated by how iteration 1 promotes $B$, $C$, $U$, $P2$, and $P1$.
Since each queue is processed front-to-back,
$O_3$ follows the same strategy of picking larger relations first
as the LargestRoot algorithm. In particular, we show that $O_3$ processes a \textit{leading candidate} at each round, that is, the hyperedge of maximum size in the top bucket of $\#marked$ with respect to one of the current candidate classes.

\begin{lemma}\label{lem:sfLeadCandSketch}
    Given an $\alpha$-acyclic hypergraph $H$, the $O_3$ execution on $H$ processes a leading candidate at each round.
\end{lemma}
\begin{proof}
    We show by induction on the $O_3$ hyperedge processing sequence of $H$ the following stronger invariant:

    \textbf{Inductive invariant.}
    After any round $i$ of the $O_3$ hyperedge processing sequence, for any pair of unprocessed hyperedges $h_1$, $h_2$ such that $\rho_i(h_1)=\rho_i(h_2)$ ($|\rho_i(h_1)|=j$) and $\size(h_1) > \size(h_2)$, hyperedge $h_1$ appears earlier in $\#marked[j]$ than $h_2$.\footnote{We let $\rho_i(h)$ indicate the set of vertices of an unprocessed hyperedge $h$ that have already been marked after the $i$-th hyperedge is processed.}

    \textbf{Base case.} Initially all hyperedges are in $\#marked[0]$ (so $\rho_0(h) = \emptyset$ for all $h \in R(H)$) and sorted in decreasing order.

    \textbf{Inductive step.} Assume that the inductive invariant holds up to the $(i-1)$-th processed hyperedge in the $O_3$ hyperedge processing sequence, and let $S_i$ be the vertices being marked under the processing of the $i$-th hyperedge. First note that since any vertex of $X(H)$ is only marked once during the $O_3$ execution, any pair of hyperedges $h_1, h_2$ such that $\rho_{i-1}(h_1) \neq \rho_{i-1}(h_2)$ cannot satisfy $\rho_{i}(h_1) = \rho_{i}(h_2)$ and so the inductive invariant holds vacuously for these pairs. We therefore consider only pairs of hyperedges $h_1$, $h_2$ such that $\rho_{i-1}(h_1) = \rho_{i-1}(h_2)$. If $h_1 \cap S_i \neq h_2 \cap S_i$, then $\rho_{i}(h_1) \neq \rho_{i}(h_2)$ after marking the vertices $S_i$ and the inductive invariant again holds vacuously. If instead $h_1 \cap S_i = h_2 \cap S_i$, then upon marking the first vertex in $h_1 \cap S_i$, hyperedge $h_1$ is promoted to array $\#marked[j+1]$ before hyperedge $h_2$ since $h_1$ appears earlier in $\#marked[j]$ than $h_2$ by the induction hypothesis. The same holds upon marking all subsequent vertices in $h_1 \cap S_i$ and so the inductive invariant holds also after round $i$. This concludes the inductive step.

    Since $O_3$ always processes the first hyperedge $h$ in $\#marked[k]$ ($k$ is the largest index of a non-empty
    array), $h$ must be a leading candidate.
\end{proof}

In Proposition~\ref{prop:leadingCandidateConfluence} we show that any MCS execution processing a leading candidate at each round produces the same join tree as $\mathrm{LargestRoot}$, completing the equivalence of $O_3$ and $\mathrm{LargestRoot}$.
\section{Further Optimizations}\label{sec:deepening}

The $O_3$ algorithm constructs a {\em size-first join tree}, where the larger relations are placed closer to the root and each inner node tends to have many children.
Therefore, the tree is shallow and branches wide.
This is desirable for the top-down pass of an instance-optimal join algorithm, where an inner node broadcasts its information downward. A shallow tree reaches every relation in few hops, and its large fan-out enables better parallelism.
The preceding bottom-up pass also favors a tree with larger relations on top such that the build side is always smaller.
However, it demands a different tree shape that is deep with small fan-out~\cite{qiao2026vldb}.
A deep tree enforces more aggressive filtering early on to further shrink the size of each build side, as
the procedure goes from leaves to the root.
Therefore, we propose a deepening algorithm shown in Algorithm~\ref{algo:deepen} to further optimize the size-first tree constructed by the $O_3$ algorithm.
The deep tree plays the same role as the second tree constructed by $\mathrm{LargestRoot}^+$ in RPT+~\cite{qiao2026vldb}, though the two constructions may differ (Section~\ref{sec:eval-e2e}).

\begin{algorithm}[t]
\caption{Deepen}\label{algo:deepen}
    \DontPrintSemicolon
    \KwIn{$\alpha$-acyclic hypergraph $\hyp(\X, \R)$
    and a size-first tree $\T$
    }
    \KwOut{deep tree $\T^d$}

    \lFor{$\x \in \X$}{$id(\x) \gets 0$}

    $id^{-1}(0) \gets Null$

    $pq \gets MaxHeap();\quad
    pq.push(\text{root}(\T));\quad
    n \gets 1$

    \While{$pq$ is not empty}
    {
        $\rel \gets pq.pop()$

        $maxVid \gets \max_{\x \in \rel}id(\x)$

        $\T^d \gets \T^d \cup \{(\rel, id^{-1}(maxVid))\}$

        $id^{-1}(n) \gets \rel$

        \lFor{$\x \in \rel$}{$id(\x) \gets n$}

        $n \gets n + 1$

        \For{$\rel' \in \children(\rel)$}
        {
            $pq.push(\rel')$
        }
    }

    \Return{$\T^d$}
\end{algorithm}

\begin{algorithm}[t]
\caption{Leaf-Prune}\label{algo:leaf_pruning}
    \DontPrintSemicolon
    \KwIn{tree $\T_\rel$
    }
    \KwOut{pruned tree $\T'_\rel$}

    $\T'_\rel \gets \T_\rel$

    \For{each leaf $\rel'$ of $\T'_\rel$}{
        \If{
        no base-table filter
        and
        PK/FK join with its parent}
        {
            remove $\rel'$ from $\T'_\rel$
        }
    }

    \If{$\T'_\rel = \T_\rel$}
    {
        \Return{$\T'_\rel$}
    }

    \Return{Leaf-Prune ($\T'_\rel$)}
\end{algorithm}

Algorithm~\ref{algo:deepen} reshapes a size-first tree with best-first search from the root.
A max-heap holds the relations that may be placed next.
Upon the examination of a relation,
all its children in the original size-first tree are pushed.
The heap prioritizes
cardinality such that it always pops the largest relation, breaking ties by join-graph degree, namely the number of relations it joins with. A popped relation $\rel$ is then reattached. Instead of
keeping its size-first parent designated by the $O_3$ algorithm, we connect it to the most recently placed relation sharing at least
one of $\rel$'s attributes.
Since larger relations are placed earlier,
each new relation is reattached to the deepest and most recently placed ancestor.
The mechanism draws the shallow and wide size-first tree out into a deep one.
We therefore call the resulting tree the {\em deep tree}, denoted as $\T^d$.
Algorithm~\ref{algo:deepen} runs in log-linear time, as each relation enters and leaves the heap
exactly once. \looseness=-1

While Algorithm~\ref{algo:o3} produces a size-first
 join tree for any $\alpha$-acyclic query,
deepening may break the running intersection
property of Definition~\ref{def:join-tree}. Consider relations $R(x,y,z)$, $S(x,y)$, and
$T(y,z)$ with $\size(R)>\size(S)>\size(T)$. Algorithm~\ref{algo:o3} roots the size-first tree at
the largest relation $R$ with
$S$ and $T$ as its children. Algorithm~\ref{algo:deepen} places $S$ beneath $R$ and then $T$ beneath $S$, producing the chain $R$--$S$--$T$, on which
$z\in R\cap T$ but $z \not\in S$.
In general, Algorithm~\ref{algo:deepen} produces a join tree
 only for the more restricted class of
 Berge-acyclic queries~\cite{DBLP:journals/jacm/Fagin83}.
This is not a serious limitation, as nearly all
 $\alpha$-acyclic queries found in practice
 are also Berge-acyclic~\cite{luo_et_al:LIPIcs.ICDT.2026.17}.
Table~\ref{tab:acyclic_benchmarks} confirms this on the benchmarks
 used in Section~\ref{sec:evaluation}, where Berge-acyclic queries account for
 86.4\% of TPC-H, 100\% of JOB, and 98.3\% of SQLStorm.
\begin{table}[b]
  \centering
  \begin{tabular}{lrrr}
    \toprule
    Benchmark & \#Queries & \#$\alpha$-acyclic & \#Berge-acyclic \\
    \midrule
    TPC-H    & 22            & 21        & 19        \\
    JOB      & 113           & 113       & 113       \\
    SQLStorm & 10{,}367$^*$  & 10{,}351  & 10{,}190  \\
    \bottomrule
  \end{tabular}
  \caption{Number of $\alpha$-acyclic and Berge-acyclic queries per benchmark.
  $^*$The SQLStorm queries that stock DuckDB runs without error or timeout.}
  \label{tab:acyclic_benchmarks}
  \Description{}
\end{table}
Moreover, even when Algorithm~\ref{algo:deepen} produces a tree violating RIP and therefore may
 not guarantee full semi-join reduction, it still guarantees correct query
execution.

\begin{figure}[t]
  \centering
  \resizebox{0.5\linewidth}{!}{%
\begin{tikzpicture}[
    relnode/.style={draw,rounded corners=2pt,fill=white,inner sep=2.5pt,
                    align=center,font=\small},
    root/.style={relnode,line width=1pt},
    tedge/.style={draw=black!75,line width=0.7pt},
    keylbl/.style={font=\scriptsize\itshape,fill=white,inner sep=1pt}]

  \node[root]    (PHist)  at (0,4)     {{\itshape PostHistory}\\[-1pt]{\scriptsize 850k}};
  \node[relnode] (Badges) at (0,3)     {{\itshape Badges}\\[-1pt]{\scriptsize 400k}};
  \node[relnode] (Comm)   at (0,2)     {{\itshape Comments}\\[-1pt]{\scriptsize 350k}};
  \node[relnode] (Users)  at (0,1)     {{\itshape Users}\\[-1pt]{\scriptsize 270k}};
  \node[relnode] (Posts2) at (0,0)     {{\itshape Posts-2}\\[-1pt]{\scriptsize 250k$+1$}};
  \node[relnode] (Posts1) at (-1.6,-1) {{\itshape Posts-1}\\[-1pt]{\scriptsize 250k}};
  \node[relnode] (Votes)  at (-1.6,-2) {{\itshape Votes}\\[-1pt]{\scriptsize 90k}};
  \node[relnode] (PTypes) at (1.4,-1)  {{\itshape PostTypes}\\[-1pt]{\scriptsize 7}};

  \draw[tedge] (PHist)--(Badges);  \draw[tedge] (Badges)--(Comm);
  \draw[tedge] (Comm)--(Users);    \draw[tedge] (Users)--(Posts2);
  \draw[tedge] (Posts2)--(Posts1);
  \draw[tedge] (Posts1)--(Votes);
  \draw[tedge] (Posts2)--(PTypes);
\end{tikzpicture}}
  \caption{The deep tree of SQLStorm \texttt{8635}, obtained by deepening the size-first tree of
  Figure~\ref{fig:sms_tree_8635}.}
  \label{fig:deep_tree_8635}
  \Description{}
\end{figure}
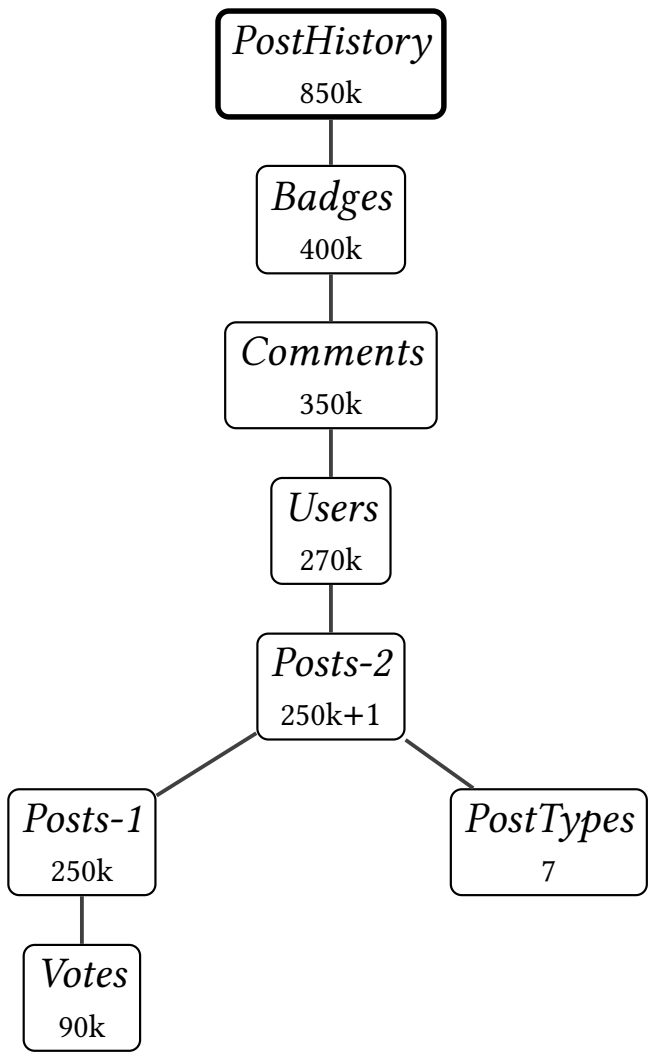

\begin{example}[Deepening query 8635]\label{ex:deepen-8635}
Deepening the size-first tree of Figure~\ref{fig:sms_tree_8635} visits the relations in
decreasing-size order.
\textit{PostHistory} is the root.
\textit{Badges} (400k) is popped first and placed beneath it.
\textit{Comments} (350k) then attaches beneath
\textit{Badges}, \textit{Users} (270k) beneath \textit{Comments}, \textit{Posts-2} (250k$+1$)
beneath \textit{Users}, and \textit{Posts-1} (250k) beneath \textit{Posts-2}, so the relations sharing join attribute $y$ line up into a chain in decreasing size.
\textit{Posts-1} pulls in \textit{Votes} through another key $x$,
while \textit{PostTypes} hangs off \textit{Posts-2} through $z$. The bushy size-first tree
becomes the near-linear deep tree in Figure~\ref{fig:deep_tree_8635}.
Since the query is Berge-acyclic, the deep tree is indeed a join tree.
\end{example}

Another common pattern found in real-world queries
 is key--foreign-key joins, where
 the primary key side has no base-table filters.
Such joins can be {\em pruned} from the
 semi-join reduction passes following the reasoning
 below.
By referential integrity, every foreign-key value already has a matching key,
so probing against such a child relation is non-selective.
The reverse direction rarely filters anything
either, as the key side typically spans the whole join-attribute domain~\cite{yang_accelerate_2025}.
Such PK--FK joins without selective predicates are thus known to gain negligible benefit~\cite{zhao2025debunking,qiao2026vldb}.
Motivated by this observation,
 we design Algorithm~\ref{algo:leaf_pruning}
 to remove such leaves repeatedly until none
remain, limiting the build sides during the bottom-up pass to only the effective ones.
\section{Null-Protected Joins}\label{sec:outerjoins}

We have limited our discussion so far to inner joins that allow
the instance-optimal join algorithms to filter either side of a join predicate.
Real-world queries are rarely so accommodating.
The original SQLStorm query \texttt{8635} in our running example joins most of its eight relations with left outer joins.
To make our Algorithms~\ref{algo:o3} and~\ref{algo:deepen} applicable in real-world scenarios,
we introduce a directional protection model and show that it changes the plan substantially.

\subsection{Preserved Sides and Null-Protection}

Left, right, and full outer joins do not allow the information to flow freely in either direction along a join graph edge.
One or both sides can be preserved, meaning that their
tuples must appear in the result even without a matching tuple on the other side.
Those result tuples are padded with nulls. We call those null-protected joins.

Consider an equi-join predicate between relations $\rel$ and $\rel'$ on a shared key $\x$. We say $\rel$ is \emph{null-protected} at $\x$ if $\rel$ lies on a preserved side of the join on $\x$.
Depending on the join type, either or both sides can be protected.
Concretely, neither is protected in an inner join, as opposed to a full outer join,
where both are. The left side of a left join is protected, just as the right side of a right join is.

Protection is crucial to ensure the correctness of join results.
Consider a simple query where relation $\rel$ left joins $\rel'$. Filtering $\rel$ by probing against $\rel'$ discards tuples that must be kept, compromising the correctness of the join result.
Therefore, we need a principled way to prevent a relation from being filtered against an illegal one.

\subsection{The Directed Join Graph}\label{sec:dirjoingraph}

\begin{figure}[t]
  \centering
  \resizebox{.9\linewidth}{!}{%
\begin{tikzpicture}[
    relnode/.style={draw,rounded corners=2pt,fill=white,inner sep=2.5pt,
                    align=center,font=\small},
    blocked/.style={dashed,draw=black!25,line width=0.6pt},
    bf/.style={->,line width=1pt,draw=black},
    bfinner/.style={<->,line width=1pt,draw=black},
    keylbl/.style={font=\scriptsize\itshape,fill=white,inner sep=1pt}]

  \node[relnode] (Users)  at (0,1.56)    {{\itshape Users}\\[-1pt]{\scriptsize 270k}};
  \node[relnode] (Posts2) at (1.5,0.68)  {{\itshape Posts-2}\\[-1pt]{\scriptsize 250k$+1$}};
  \node[relnode] (PHist)  at (1.5,-1) {{\itshape PostHistory}\\[-1pt]{\scriptsize 850k}};
  \node[relnode] (Comm)   at (0,-1.84)   {{\itshape Comments}\\[-1pt]{\scriptsize 350k}};
  \node[relnode] (Badges) at (-1.52,-1){{\itshape Badges}\\[-1pt]{\scriptsize 400k}};
  \node[relnode] (Posts1) at (-1.52,0.68) {{\itshape Posts-1}\\[-1pt]{\scriptsize 250k}};
  \node[relnode] (Votes)  at (-2.69,1.56) {{\itshape Votes}\\[-1pt]{\scriptsize 90k}};
  \node[relnode] (PTypes) at (2.94,1.56)  {{\itshape PostTypes}\\[-1pt]{\scriptsize 7}};

  \draw[blocked] (PHist)--(Comm)    (PHist)--(Badges)  (PHist)--(Posts1)
                 (Comm)--(Badges)   (Comm)--(Posts1)
                 (Badges)--(Posts1);

  \draw[bfinner] (Users)--(Posts2);          %
  \draw[bf] (Users)--(Posts1);               %
  \draw[bf] (Users)--(Badges);               %
  \draw[bf] (Posts2)--(PHist);               %
  \draw[bf] (Posts2)--(Comm);                %
  \draw[bf] (Posts1)--(Votes);
  \draw[bf] (Posts2)--(PTypes.south west);

  \draw[bf] (Users)--(Comm);                 %
  \draw[bf] (Users)--(PHist);                %
  \draw[bf] (Posts2)--(Badges);              %
  \draw[bf] (Posts2)--(Posts1);              %
\end{tikzpicture}}
  \caption{Directed join graph of SQLStorm \texttt{8635}, where each solid arrow points to an unprotected side and a dashed line in gray shows an edge removed from the undirected join graph of Figure~\ref{fig:ex:sql}.}
  \label{fig:joingraph_dir_8635}
  \Description{}
\end{figure}
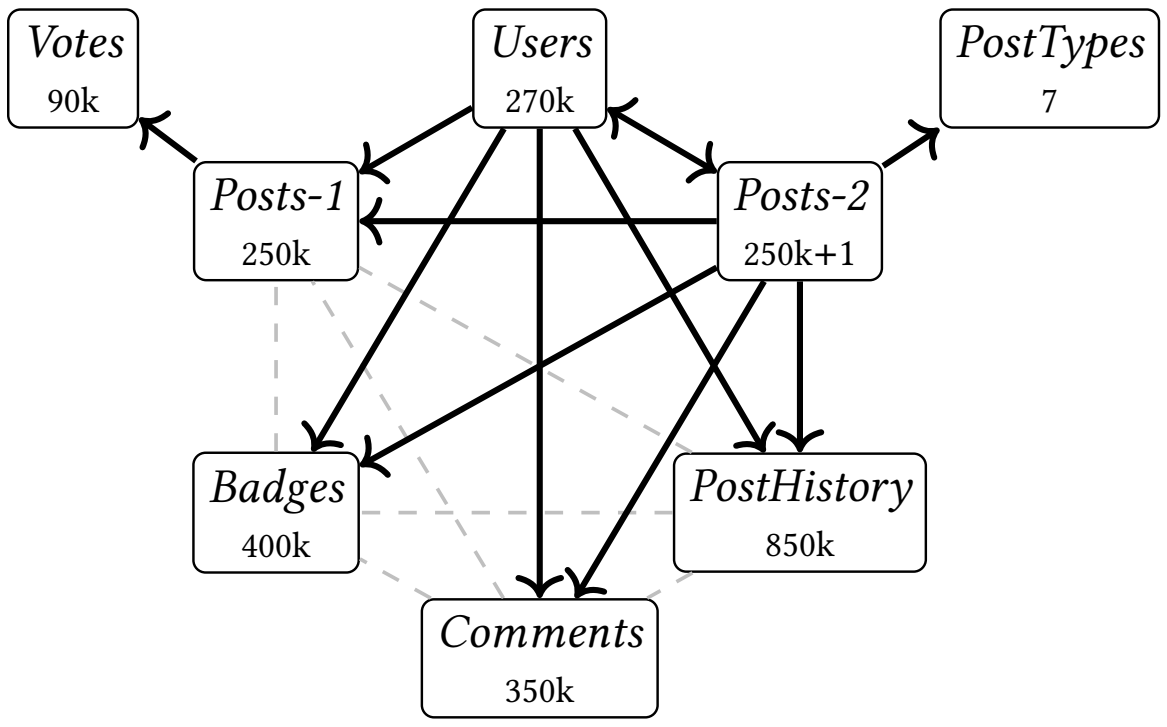

We introduce the \emph{directed} join graph where the edge direction prohibits filtering a null-protected side.
Between each pair of relations that share a join
predicate, there is no edge pointing into the protected side.
An inner-join edge stays bidirectional.
A left-join or right-join edge becomes a single arrow pointing \emph{away} from the
null-protected side.
A full outer join is not part of any directed join graph, for both sides are protected.
Figure~\ref{fig:joingraph_dir_8635} shows the
directed join graph for SQLStorm \texttt{8635}, trimming the dense clique core of
Figure~\ref{fig:ex:sql} into a sparse one with two hubs, \textit{Users} and \textit{Posts-2}.

For SQLStorm \texttt{8635}, the only inner join between
\textit{Users} and \textit{Posts-2} is the lone bidirectional edge.
Every other join predicate is a one-way arrow pointing to an unprotected side and away from its null-protected side.
An instance-optimal join may use those two hubs to filter other tables, but never filter out any tuple from
them by probing against, for example, \textit{Comments}.

Though the largest relation of the query is \textit{PostHistory} with 850k tuples,
it never serves as the build side. We can safely place it at a leaf of a deep tree without the heavy cost of building a big temporary data structure.
On the other hand,
rooting a size-first tree at it does not allow broadcasting its information to filter its children.
Therefore, we should exclude it from the candidates of the root. \looseness=-1

\subsection{Exposure, Protection, and Absorption Scores}

In a directed join graph, we aggregate an edge's protection information
into three per-relation scores for root selection and deepening.

The \emph{exposure score} is defined as the out-degree of a relation, to measure for how many other
relations it can serve as the build side. The \emph{absorption score} is defined as its in-degree,
to measure how many other relations it can probe against.
The \emph{protection score} is the number of joins incident to a relation minus its exposure score,
as an alternative tie-breaker for root selection and deepening.
For an \textsc{inner} predicate, both relations gain exposure and
absorption. For a \textsc{full outer} join, neither does, but both gain protection instead.

In the previous sections, we only considered the situation where every join is inner and
no relation is null-protected, so the protection score is $0$ everywhere.
The exposure and absorption both collapse to a relation's incident joins.
The directional handling adds no asymptotic cost to our algorithms,
 as the protection flags and the three scores are set per join predicate
 in the single pass that builds the hypergraph (Appendix~\ref{app:implementation}).

\subsection{Root Selection under Null-Protection}

A relation is a \emph{root candidate} only if its exposure is at least one, namely that it must be able to
serve as the build side for some other relation.
Among the candidates, the one with the largest cardinality is chosen as the root, breaking ties by exposure (descending) and then protection (ascending).
In addition, it must either carry a base-table filter or connect at least two relations with different join attributes~\cite{zhao2025debunking,qiao2026vldb}.
The first requirement of base-table filter ensures that a root candidate can effectively remove dangling tuples from other relations even when
the bottom-up pass is partially or fully blocked by null-protection.
The second requirement of connectivity emphasizes its capacity to enable sideways information passing among otherwise disconnected subtrees.

When all joins are full outer joins, the directed join graph has only isolated vertices without any edge, indicating
zero exposure everywhere.
No root relation is chosen. As a result, the entire semi-join reduction is skipped.
Skipping is sound, because every relation is null-protected. The removal of any tuple would compromise the final join results.
A component can also end up with no root candidate when exposure is positive but no relation
carries a base-table filter and every relation only touches a single join attribute.
In such a case, each relation carries a full set of each join attribute.
Skipping the semi-join reduction avoids the likely high cost that empirically rarely brings much benefit~\cite{qiao2026vldb}.

\begin{figure}[t]
  \centering
  \resizebox{0.92\linewidth}{!}{%
\begin{tikzpicture}[
    relnode/.style={draw,rounded corners=2pt,fill=white,inner sep=2.5pt,
                    align=center,font=\small},
    root/.style={relnode,line width=1pt},
    tedge/.style={draw=black!75,line width=0.7pt},
    fwd/.style={draw=black,line width=1pt,dashed},
    keylbl/.style={font=\scriptsize\itshape,fill=white,inner sep=1pt}]

  \node[root]    (Users)  at (0,2.82)      {{\itshape Users}\\[-1pt]{\scriptsize 270k}};
  \node[relnode] (Badges) at (-3,1.4) {{\itshape Badges}\\[-1pt]{\scriptsize 400k}};
  \node[relnode] (Comm)   at (-1.6,1.4) {{\itshape Comments}\\[-1pt]{\scriptsize 350k}};
  \node[relnode] (PHist)  at (0,1.4)    {{\itshape PostHistory}\\[-1pt]{\scriptsize 850k}};
  \node[relnode] (Posts1) at (1.4,1.4)  {{\itshape Posts-1}\\[-1pt]{\scriptsize 250k}};
  \node[relnode] (Posts2) at (2.7,1.4)  {{\itshape Posts-2}\\[-1pt]{\scriptsize 250k$+1$}};
  \node[relnode] (Votes)  at (1.4,0.5) {{\itshape Votes}\\[-1pt]{\scriptsize 90k}};
  \node[relnode] (PTypes) at (2.7,0.5) {{\itshape PostTypes}\\[-1pt]{\scriptsize 7}};

  \draw[tedge] (Users)--(Badges);  \draw[tedge] (Users)--(Comm);
  \draw[tedge] (Users)--(PHist);   \draw[tedge] (Users)--(Posts1);
  \draw[tedge] (Users)--(Posts2);
  \draw[tedge] (Posts1)--(Votes);
  \draw[tedge] (Posts2)--(PTypes);

  \draw[fwd,transform canvas={xshift=2.0pt,yshift=3.4pt}] (Users) -- (Posts2);

\end{tikzpicture}}
  \caption{Protection-aware trees of SQLStorm \texttt{8635}.
  }
  \label{fig:sms_tree_8635_outer}
  \Description{}
\end{figure}
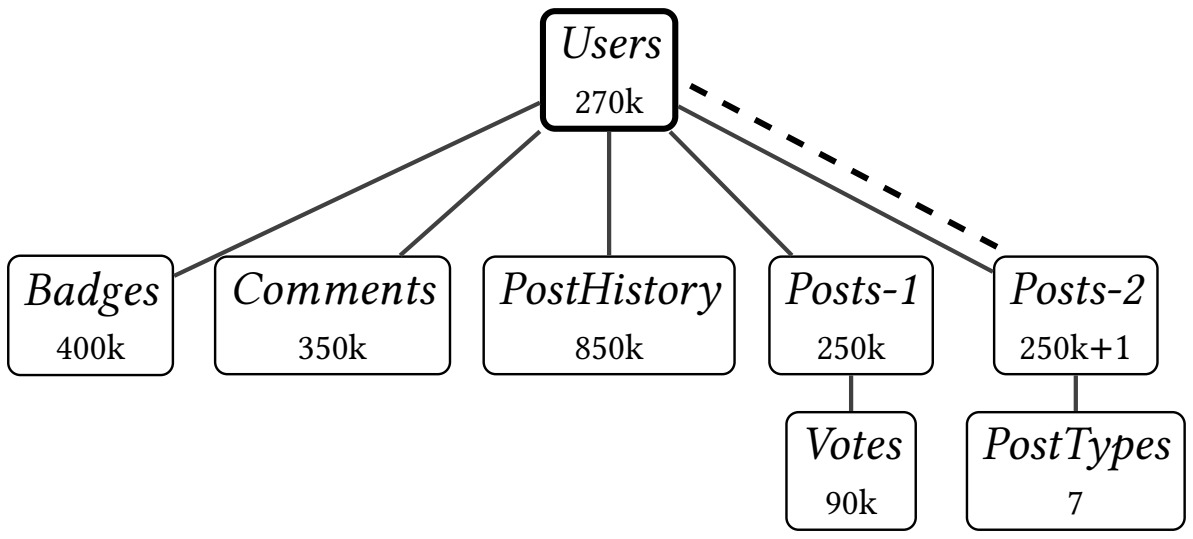

For SQLStorm \texttt{8635}, null-protection overturns the choice of root we made in Section~\ref{sec:sms}.
\textit{PostHistory} (850k) is the largest relation, selected as the root when we regard every join as an
inner join.
Factoring in the left joins as shown in Figure~\ref{fig:joingraph_dir_8635},
\textit{PostHistory} has zero exposure, for its only join predicate
reaches the null-protected side \textit{Posts-2}.
So probing \textit{Posts-2} against \textit{PostHistory} is blocked.
\textit{Badges} and \textit{Comments} are disqualified for the same reason.
The largest
relation that can serve as the build side is \textit{Users} (270k) with a base-table filter.
It is safe to probe \textit{Posts-1}, \textit{Posts-2},
\textit{Badges}, \textit{PostHistory}, and \textit{Comments} against it.
We therefore pick \textit{Users} instead of \textit{PostHistory} as the root to
run the $O_3$ algorithm for constructing the size-first tree as shown
by the solid edges in Figure~\ref{fig:sms_tree_8635_outer}.

We are only protection-aware for root selection. To enforce the chosen relation as the root of a size-first tree, we enqueue the chosen relation first into $\#marked[0]$ before any other relations that are enqueued in descending order of size. Otherwise, the execution of the $O_3$ algorithm is exactly the same as Algorithm~\ref{algo:o3}.
The protection-agnostic execution preserves all join graph edges for the later construction of the deep tree.
Notice that not every edge in the size-first tree allows probing a child against the parent. A simple runtime check is devised.

\begin{algorithm}[t]
\caption{Protection-aware Deepen\\ (whose differences
from Algorithm~\ref{algo:deepen} are \underline{\textcolor{red}{highlighted}})}\label{algo:select_deepen}
    \DontPrintSemicolon

    \setcounter{AlgoLine}{2}
    $pq \gets \underline{\textcolor{red}{MaxHeap}()} \dots$

    \While{$pq$ is not empty}
    {

        $\dots$

        \setcounter{AlgoLine}{10}

        \For{$\rel' \in \children(\rel)$}
        {
            \lIf{$\rel$ is \underline{\textcolor{red}{null-protected}}}
            {\textbf{continue}}

            $pq.push(\rel')$
        }
    }

    \Return{$\T^d$}
\end{algorithm}

\subsection{Protection-aware Deepening}

With null-protected joins, the deep tree of Section~\ref{sec:deepening} must draw a subtree into
its chains only through joins whose parent side can be reduced against other relations.
We make Algorithm~\ref{algo:deepen} protection-aware with two changes
highlighted in red in Algorithm~\ref{algo:select_deepen}.
First, the max-heap priority is updated to accommodate null-protected joins.
A relation with a positive absorption score, namely eligible to be a probe side,
ranks above those with zero absorption.
We can divide all relations into two groups of zero and non-zero absorption scores.
Within the zero-absorption group, the heap pops in decreasing cardinality.
Within the non-zero group, the ties of cardinality are broken by absorption, prioritizing higher absorption.
Second, we devise a boolean gate on the children such that
whenever a popped relation $\rel$ is expanded, its
child $\rel'$ is enqueued only if $\rel$ is not null-protected at the join keys shared with $\rel'$.
Only then can $\rel$ be safely probed against $\rel'$ in the bottom-up pass of semi-join reduction.

When every join is inner, no relation is null-protected. The gate never fires.
A relation's absorption score measures its degree in the join graph,
so the priority degenerates to (cardinality, join graph degree).
Algorithm~\ref{algo:select_deepen} behaves exactly the same as Algorithm~\ref{algo:deepen}.

For SQLStorm \texttt{8635}, the impact of protection awareness is evident.
Consider its directed join graph in Figure~\ref{fig:joingraph_dir_8635} and the size-first tree as shown by the solid edges in Figure~\ref{fig:sms_tree_8635_outer}:
the parent side of every join is null-protected except the inner join between
\textit{Users} and \textit{Posts-2}.
While expanding the root \textit{Users}, Algorithm~\ref{algo:select_deepen} therefore enqueues only \textit{Posts-2}, whose own child \textit{PostTypes} is gated.
The protection-aware deep tree has only one edge between
\textit{Users} and \textit{Posts-2} shown by the dashed edge in
Figure~\ref{fig:sms_tree_8635_outer}.
It is a direct consequence of the query's pervasive left joins.
\section{Implementation}\label{sec:implementation}

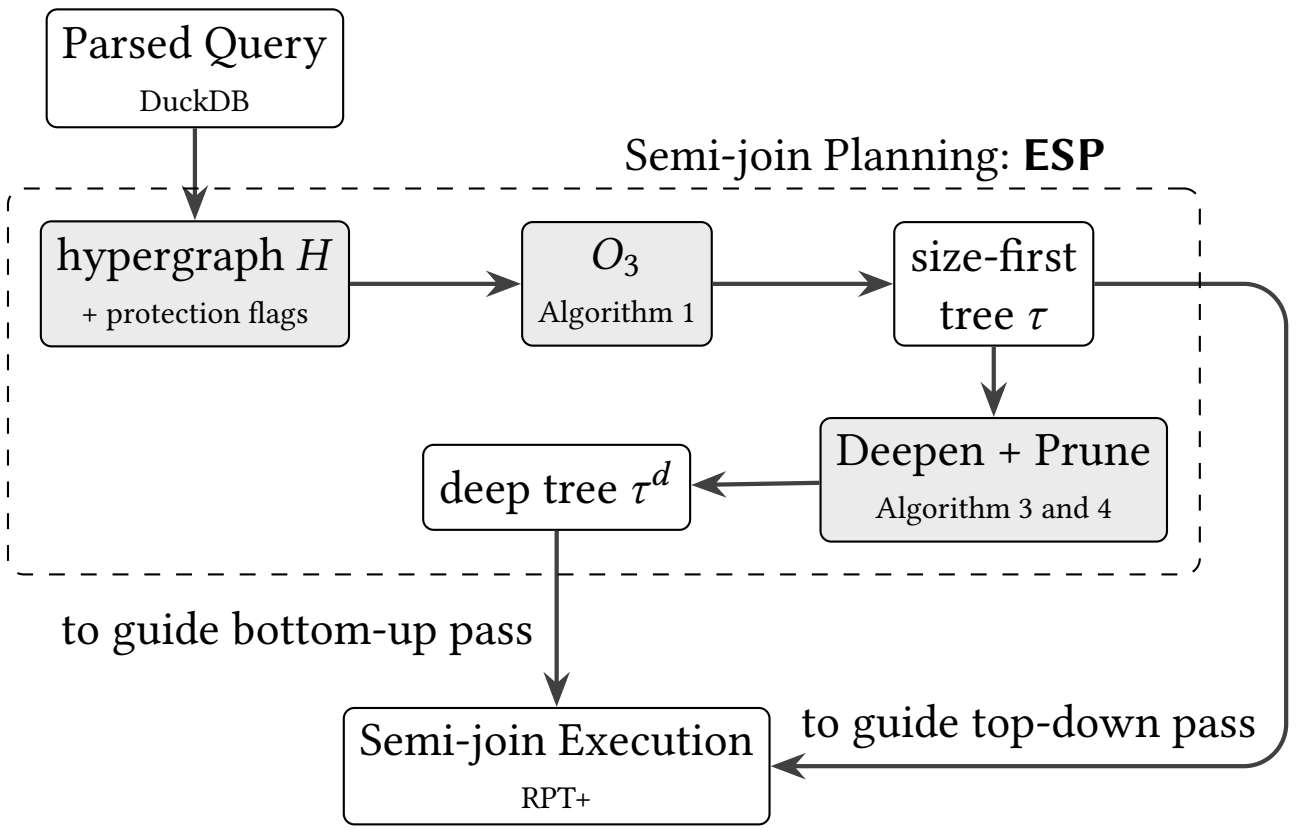
\begin{figure}[t]
  \centering
  \resizebox{\linewidth}{!}{%
\begin{tikzpicture}[
    artifact/.style={draw,rounded corners=2pt,fill=white,inner sep=3pt,
                     align=center},
    stage/.style={artifact,fill=black!8},
    note/.style={align=center},
    flow/.style={draw=black!75,line width=0.8pt,-{Stealth}}]

  \node[artifact] (plan) at (3.2, 1.43)    {Parsed Query\\[-1pt]
                                        \scriptsize DuckDB};
  \node[stage]    (hg)   at (3.2,0)  {hypergraph $\hyp$
                                        \\[-1pt]
                                      \scriptsize + protection flags
                                      };
  \node[stage]    (sms)  at (6.0,0)  {$O_3$\\[-1pt]
                                      \scriptsize Algorithm~\ref{algo:o3}
                                      };
  \node[artifact] (shal) at (8.5,0)  {size-first\\tree $\T$};

  \node[stage]    (deep) at (8.5,-1.3) {Deepen + Prune\\[-1pt]
                                        \scriptsize Algorithm~\ref{algo:leaf_pruning} and~\ref{algo:select_deepen}
                                        };
  \node[artifact] (dtree)at (5.6,-1.35) {deep tree $\T^d$};
  \node[artifact] (pt)   at (5.6,-3.2) {Semi-join Execution\\[-1pt]
                                        \scriptsize RPT+};

  \draw[flow] (plan) -- (hg);
  \draw[flow] (hg)   -- (sms);
  \draw[flow] (sms)  -- (shal);
  \draw[flow] (shal) -- (deep);
  \draw[flow] (deep) -- (dtree);
  \draw[flow] (dtree)-- (pt) node[note, left=1pt, pos=0.58] {to guide bottom-up pass};
  \draw[flow,rounded corners=8pt]
      (shal.east) -- (10.44,0) -- (10.44,-3.2)
      -- (8,-3.2) node[note, pos=0.7, above] {to guide top-down pass}
      -- (pt.east);

  \node[draw,dashed,rounded corners=3pt,inner sep=6pt,
        fit=(hg)(sms)(shal)(deep)(dtree)] (esp) {};
  \node[anchor=south west,inner sep=1pt]
        at ([xshift=1mm]esp.north) {Semi-join Planning: \textbf{\sys{}}};
\end{tikzpicture}}
  \caption{The \sys{} pipeline.}
  \label{fig:pipeline}
  \Description{}
\end{figure}

We implement $O_3$ (Algorithm~\ref{algo:o3}) with protection-aware root selection, deepening (Algorithm~\ref{algo:select_deepen}) and pruning (Algorithm~\ref{algo:leaf_pruning}) as the Efficient Semi-join Planner (\sys{}), whose components are shown in Figure~\ref{fig:pipeline}.
From the parsed query, \sys{} builds the query hypergraph with the
protection flags for any null-protected joins as detailed in Section~\ref{sec:outerjoins}.
It then proceeds to construct the size-first tree for the
top-down pass with the linear-time Algorithm~\ref{algo:o3} before
deriving the deep tree for the bottom-up pass with the log-linear-time
Algorithm~\ref{algo:select_deepen} and Algorithm~\ref{algo:leaf_pruning}.
We reuse the semi-join execution of
the RPT+ engine~\cite{qiao2026vldb}, which is built on DuckDB
v1.3.0~\cite{raasveldt2019duckdb}
with Bloom-filter construction, probing, and its runtime adaptivity.

A final optimization is the suspension of stock DuckDB's clique expansion, which lies outside \sys{} itself.
DuckDB's optimizer by default resolves the transitive closure of join clauses
and builds a clique over the participating relations.
We suspend this expansion,
so that only a spanning tree of each class survives.
The extra clique edges are redundant in the presence of
semi-join reduction, which aggressively filters out the dangling tuples~\cite{zhao2025debunking}.
This suspension dramatically shrinks the search space where the downstream join-order optimizer looks for a good plan.
It therefore speeds up the entire query optimization process,
without sacrificing the efficiency of query execution, as shown later in
Section~\ref{sec:evaluation}.

To probe scalability past the capacity of DuckDB, we
also build a standalone C++ implementation of $O_3$ (Algorithm~\ref{algo:o3}).
\section{Evaluation}\label{sec:evaluation}

End-to-end query processing comprises query optimization and query execution.
Our algorithms target the former. They speed up optimization
 without slowing down execution.
Our empirical evaluation answers the following questions:
\begin{enumerate}
    \item Do our algorithms preserve the end-to-end time of small queries (Section~\ref{sec:eval-e2e})?
    \item Do our algorithms make it faster to optimize large queries (Sections~\ref{sec:eval-scaling} and~\ref{sec:eval-millions})?
    \item What limits query optimization once semi-join planning
is fast (Section~\ref{sec:eval-planning})?
\end{enumerate}

\paragraph{Baselines} We compare against two state-of-the-art algorithms as baselines.
The $\mathrm{LargestRoot}^+$ algorithm by Qiao et al.~\cite{qiao2026vldb} is the latest
semi-join planning algorithm in the (Robust) Predicate Transfer line of work~\cite{yang_predicate_2024, zhao2025debunking, qiao2026vldb},
designed to optimize instance-optimal join algorithms.
$\mathrm{LargestRoot}^+$ is implemented in the \textbf{RPT+} system built on
 top of DuckDB.
We implement \sys{} as a drop-in replacement for the planner in RPT+
 to carry out an end-to-end system comparison.
In particular, this implementation exercises all components described in this paper,
 including the join tree construction algorithm $O_3$,
 the deepening and pruning optimizations (mirroring the deep and shallow trees
 used in RPT+), as well as refinements to handle outer joins.
The other algorithm we compare against is the recent
 adaptive linearized-DP optimizer (\textbf{ALinDP})
 of Birler et al.~\cite{DBLP:conf/btw/BirlerS025}.
ALinDP targets the optimization of very large queries,
 and is implemented as a standalone C++ program without
 an execution engine.
We use a standalone implementation of $O_3$ for an algorithm-level comparison with ALinDP.
This implementation omits the additional deepening and pruning optimizations
 and the support for outer joins,
 as ALinDP lacks similar components.
We also report stock DuckDB v1.3.0 as the representative of traditional
 cost-based query optimization, which uses exhaustive dynamic programming
 for small queries and a greedy heuristic beyond a threshold.
Exhaustive optimizers such as DPccp and DPhyp~\cite{DBLP:conf/sigmod/MoerkotteN08}
 run in exponential time in the number of relations and cannot produce a plan
 at the scales of Sections~\ref{sec:eval-scaling}--\ref{sec:eval-planning}
 within a reasonable time budget.
 Therefore, we compare against the linearized ALinDP on million-relation queries.
 Within the instance-optimal join family, \sys{} matches RPT+ in query execution
 and outperforms it in optimization time.
 Against traditional optimizers, we claim better scalability of query optimization.

\paragraph{Workloads}
We use TPC-H at scale factor~100~\cite{tpch}, the Join Order Benchmark
(JOB)~\cite{DBLP:journals/pvldb/LeisGMBK015}, and the DBA workload (1\,GB) of
SQLStorm~\cite{schmidt2025sqlstorm}. Following the scope of
Section~\ref{sec:sms}, cyclic queries are excluded:
21 $\alpha$-acyclic queries are used from TPC-H, while \texttt{q05} is cyclic;
all 113 JOB queries are $\alpha$-acyclic;
and SQLStorm contributes 10{,}351 $\alpha$-acyclic queries
runnable on stock DuckDB without errors or timeouts.
To test scalability, we generate synthetic queries of 10 to 1{,}000 relations as
described in Section~\ref{sec:eval-scaling}.
To probe the capability of the $O_3$ algorithm in isolation, we
further scale synthetic queries to \emph{millions} of relations across four query
shapes (chain, clique, star, tree)
as discussed in Section~\ref{sec:eval-millions}.

\paragraph{Setup}
All experiments run on our server with an Intel Core i9-13900K CPU (24 cores, 32 threads),
125\,GiB of RAM, and a 3.6\,TB NVMe SSD.
For end-to-end execution time in Section~\ref{sec:eval-e2e}
and the semi-join planning time in Section~\ref{sec:eval-scaling},
we report the median of four runs per query.
For the semi-join planning of extra-large queries beyond DuckDB's capacity
(Section~\ref{sec:eval-millions}), we report the largest number of relations for
which our planner produces a plan within the time budget, from a single run per
query.
In Section~\ref{sec:eval-planning}, we measure total query optimization time by timing
\texttt{EXPLAIN}, which binds the query and runs every optimizer pass through physical
planning without executing the query, and report the median of four runs.

\subsection{Fast Planning Costs No Performance}\label{sec:eval-e2e}

\begin{figure*}[p]
  \centering
  \includegraphics[width=.9\linewidth]{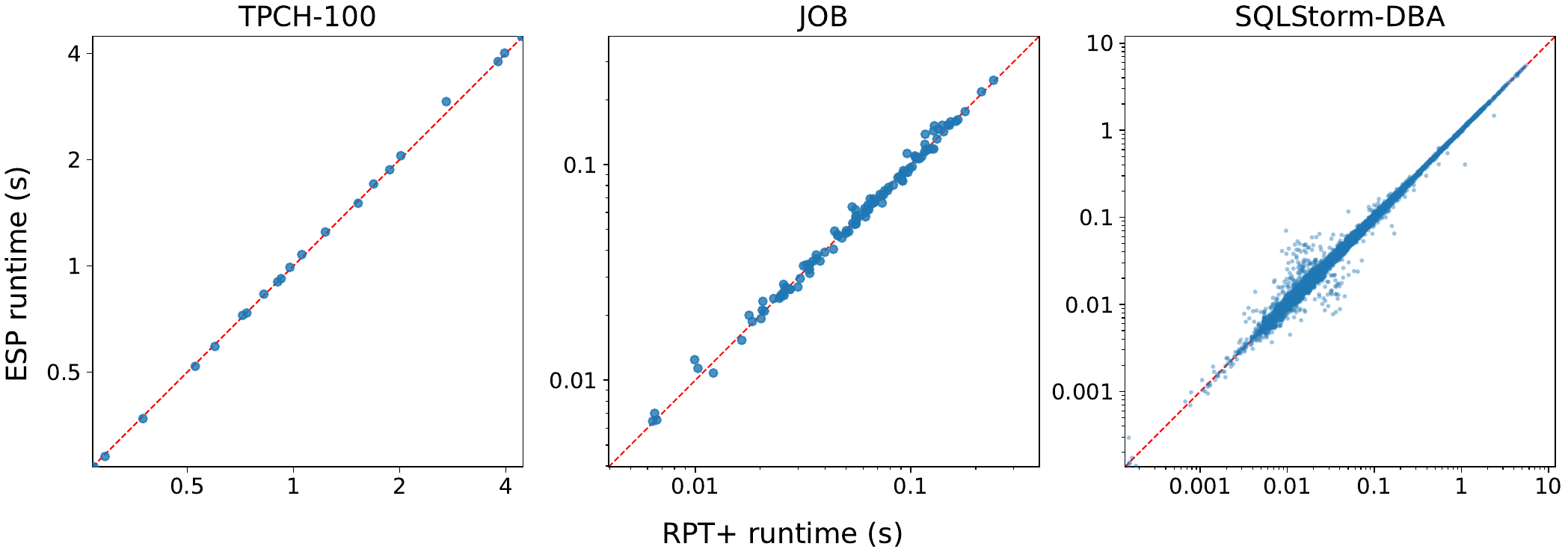}
  \caption{Per-query end-to-end runtime, \sys{} vs.\ RPT+ in log--log scale.
  }
  \label{fig:e2e-scatter}
  \Description{}
\end{figure*}

Savings in optimization time must not come at the cost of slower query execution.
After all, the goal of the optimizer is to produce fast execution plans.
Our experiments show the fast semi-join planning algorithms do not sacrifice
 plan quality on small queries found in traditional workloads.
On these small queries, optimization time is short compared with execution time.
The almost identical end-to-end times are
 empirical evidence of plan quality.
The comparison of end-to-end execution time between \sys{} and RPT+ is shown in Figure~\ref{fig:e2e-scatter}
per query across the three benchmarks.
All points concentrate on the
diagonal, indicating \sys{} is indistinguishable from RPT+.
On SQLStorm with 10k+ queries, the geometric mean of the per-query runtime ratio is
0.996 and the median is 0.999, and both planners deliver an almost identical geometric-mean 1.30$\times$
speedup over stock DuckDB.
TPC-H shows the same picture with a geomean of 0.995 and a 1.11$\times$ speedup over DuckDB.
On JOB, the geomean is 0.994 and the median is 1.005. Both planners are marginally slower than stock DuckDB (0.99$\times$ for RPT+, 0.98$\times$ for \sys{}).

\begin{figure*}[p]
    \centering
    \includegraphics[width=.9\linewidth]{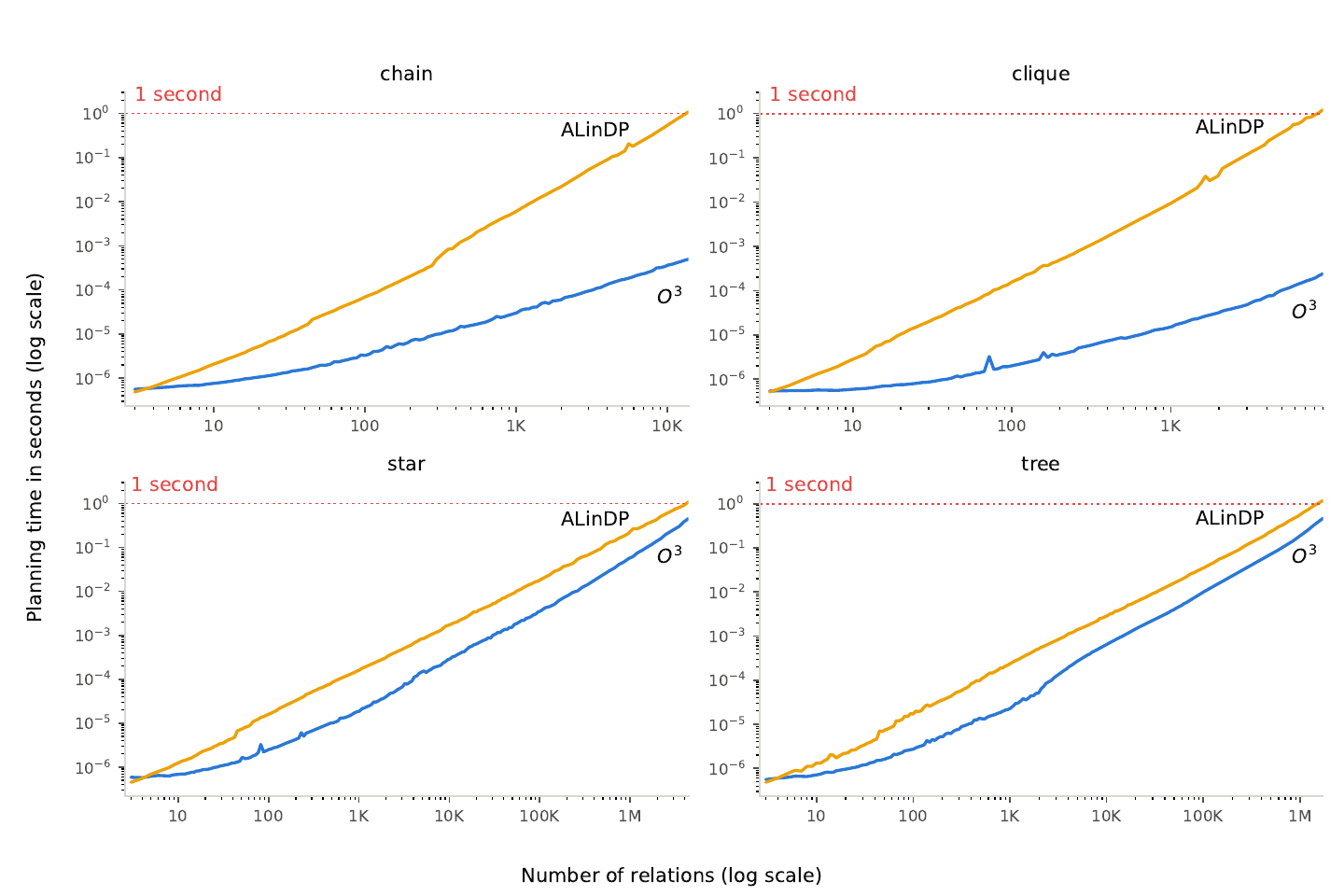}
    \caption{Planning time of $O_3$ and ALinDP for queries
    of millions of relations in 1 second.}
    \label{fig:scaling-lindp}
    \Description{}
\end{figure*}
\begin{table*}[p]
  \centering
  \begin{minipage}[t]{0.48\textwidth}
    \centering
    \begin{tabular}{lrrr}
      \toprule
      Shape & $O_3$ & ALinDP & Speedup \\
      \midrule
      Chain  & 10.1\,M & 13\,K  & $777\times$  \\
      Clique & 8.0\,M  & 8\,K   & $1000\times$  \\
      Star   & 8.0\,M  & 3.9\,M & $2\times$  \\
      Tree   & 2.8\,M  & 1.4\,M & $2\times$  \\
      \bottomrule
    \end{tabular}
    \caption{Largest query optimized within one second.}
    \label{fig:scaling-lindp-table}
    \Description{}
  \end{minipage}%
  \begin{minipage}[t]{0.48\textwidth}
    \centering
    \begin{tabular}{lccc}
      \toprule
      Benchmark & \#Queries & Same fwd. tree & Same bwd. tree \\
      \midrule
      JOB & 113 & 36 (31.9\%) & 113 (100\%) \\
      TPC-H & 21 & 10 (47.6\%) & 19 (90.5\%) \\
      SQLStorm & 478 (sample) & 152 (31.8\%) & 147 (30.8\%) \\
      \bottomrule
    \end{tabular}
    \caption{
      Comparison of
      deep tree (\sys{}) vs.\ fwd.\ tree (RPT+) and
      size-first tree (\sys{}) vs.\ bwd.\ tree (RPT+).
      }
    \label{tab:treediff}
    \Description{}
  \end{minipage}
\end{table*}

In Section~\ref{sec:sms}, we have shown that $O_3$
 produces the same shallow tree used in the
 backward pass in RPT+, when the query contains
 only inner joins.
The experiments confirm our theory:
 as shown by Table~\ref{tab:treediff},
 the backward trees match between the algorithms
 for all 113 queries in JOB.
 They differ on 2 TPC-H queries due to the presence
 of outer joins.
In SQLStorm, the majority of queries exercise
 outer joins, so far fewer of them lead to identical
 trees under the two algorithms.
This also explains the relatively wider spread
 of query run time for SQLStorm in
 Figure~\ref{fig:e2e-scatter}.

The forward trees differ more often
 than the backward trees as shown in Table~\ref{tab:treediff},
 even on JOB, which has no outer joins.
The equivalence of Section~\ref{sec:sms} concerns LargestRoot,
 which produces only the shallow backward tree.
 Its successor $\mathrm{LargestRoot}^+$ derives the deep forward tree
 with a procedure different from ours.
Our deepening (Algorithm~\ref{algo:deepen}) always transforms the entire
 size-first tree into a deep spanning tree before Leaf-Pruning
 (Algorithm~\ref{algo:leaf_pruning}) trims any ineffective leaf,
 whereas $\mathrm{LargestRoot}^+$ grows the forward tree one relation at a time
 and skips ineffective relations as it progresses.
In short, our algorithm runs faster but prunes less aggressively.
The different forward trees affect the runtime only marginally,
 as Appendix~\ref{app:job1a} illustrates on JOB query \texttt{1a}.

\subsection{Semi-join Planning Scales Log-Linearly}\label{sec:eval-scaling}

Analytic queries with hundreds of relations arise routinely from Object-Relational Mapping
workloads and view expansion~\cite{DBLP:conf/sigmod/NeumannR18,10.14778/1687553.1687572}, in which case a quadratic planner becomes the bottleneck of query processing.
Workloads with queries over thousands of tables have been reported
 for Amazon Redshift, SAP HANA, and BI
 applications~\cite{DBLP:journals/pvldb/RenenHPVDNLSKK24, DBLP:conf/btw/May0L17, 10.14778/1687553.1687572},
 but neither their queries nor their databases are public,
 so we resort to synthetic queries.
To measure
how \sys{} scales, we generate tree-shaped join
queries following the method of Neumann and
Radke~\cite{DBLP:conf/sigmod/NeumannR18}, where an $n$-relation query is
a random spanning tree
with $n-1$ equi-join edges, over relations of $\sim$1{,}000 rows each.
Each query runs against one pre-loaded database, so the data is held fixed while
 the query grows.
We sweep $n$ from 10 to 1{,}000, and report the semi-join planning
time by taking the median over four runs.

\begin{figure}
    \centering
    \includegraphics[width=\linewidth]{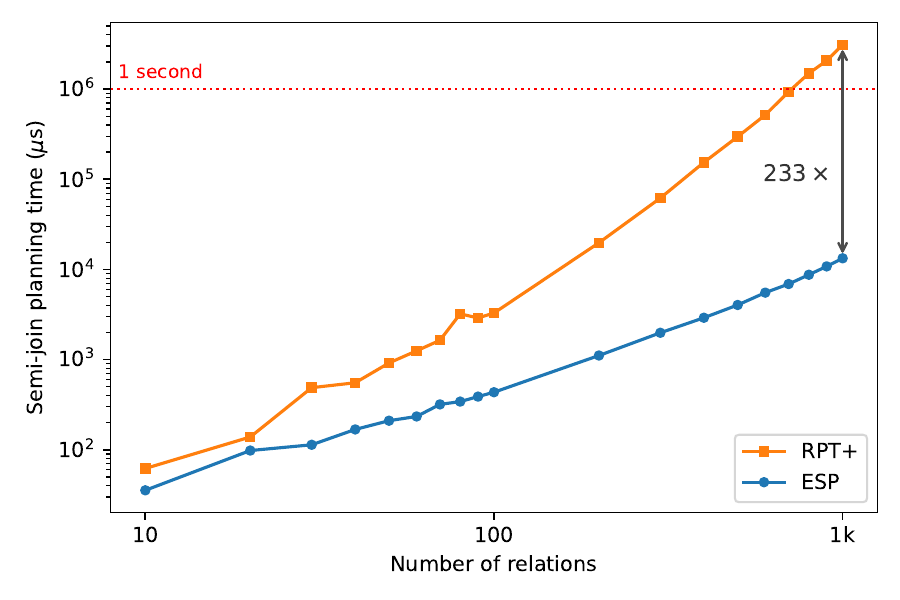}
    \caption{Semi-join planning time of \sys and RPT+ for queries
    with up to 1k relations.}
    \label{fig:build-scaling}
    \Description{}
  \end{figure}

Figure~\ref{fig:build-scaling} shows the result.
\sys{} stays in low milliseconds across the entire suite,
finishing in 0.43\,ms at 100 relations and 13.3\,ms at 1{,}000,
while the run time of RPT+ grows from 3.3\,ms to
3.1\,\emph{seconds} over the same range.
Given a time budget of one second for the semi-join planning,
RPT+ cannot handle queries with more than 700 relations.
The gap widens with $n$, from
$7.6\times$ at 100 relations to $233\times$ at 1{,}000,
as the asymptotic separation
between log-linear and quadratic construction predicts.

\subsection{Planning Millions of Relations in 1 Second}\label{sec:eval-millions}

To gauge the planning capacity of
$O_3$ beyond 1,000 relations and under a one-second time budget,
we compare a standalone implementation
against the adaptive linearized-DP optimizer
of Birler et al.~\cite{DBLP:conf/btw/BirlerS025}
 on the synthetic workload used in their paper.
This includes one query each of four shapes: chain, clique, star, and tree.
We grow the size of synthetic queries until one planner invocation exceeds
a one-second budget and record the
largest query each planner reaches. \looseness=-1

Figure~\ref{fig:scaling-lindp} and Table~\ref{fig:scaling-lindp-table} show the result.
Within one second, $O_3$
plans queries of \emph{millions} of relations on every shape, including 10.1\,M on chains,
8\,M on cliques and stars, and 2.8\,M on trees. On chain and clique queries this
is roughly $777\times$ and $1000\times$ beyond ALinDP, whose dynamic-programming
tables grow superlinearly.
On the DP-friendlier star and tree shapes the margin
narrows to $2\times$. It is worth pointing out, though, that
the two planners solve different problems: $O_3$ emits
a semi-join tree for Yannakakis-style reduction, while ALinDP emits a
linearized operator tree.

Fast query optimization is only meaningful if
 the resulting plan can be executed.
As execution usually scales exponentially
 in the query size, one may wonder if it is
 futile to optimize queries at the scale we are
 considering, if they can never be executed.
We argue that real large queries are in fact executable,
 for the following reasons.
First, these queries are usually generated by
 BI applications from ORM mappings,
 where foreign-key joins are ubiquitous.
Second, real-world queries commonly reduce
 joined tables with grouping and aggregation.
Both key joins and aggregation keep the query output
 small.
Instance-optimal joins run in linear time in the input and output size when there are no aggregates,
 and some variants retain the linear time complexity
 when aggregation follows specific structures~\cite{DBLP:journals/pacmmod/WangCDYLL25}.
As such, gigantic queries are indeed executable as long as their output is reasonably small.
On the other hand, an exponentially large output
 cannot be consumed or stored anyway,
 so developers would not be writing such queries in the first place.
For a simple illustration, we implement ad-hoc
 executors for the largest query of each shape
 in Table~\ref{fig:scaling-lindp-table},
 and execute them over randomly generated
 tables each over 1{,}000 rows.
For chain, star, clique, and tree queries,
 it takes 164.8\,s, 233.0\,s, 461.9\,s, and 171.4\,s,
 respectively,
 to compute \lstinline{COUNT(*)} over the joins.
Even the slowest of these million-relation queries executes in 7.7 minutes,
 only a fraction of the 17.6 minutes that stock DuckDB spends
 merely on optimizing a query of 1{,}000 relations (Section~\ref{sec:eval-planning}).

\begin{figure}[t]
  \centering
  \includegraphics[width=\linewidth]{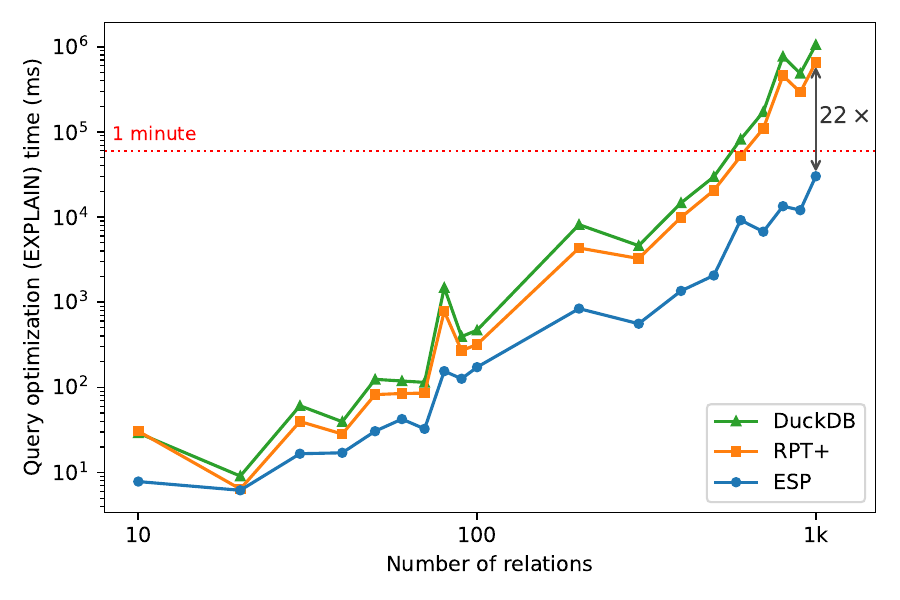}
  \caption{Total query optimization time (\texttt{EXPLAIN}) vs.\ number of relations
  in log--log scale.}
  \label{fig:explain-scaling}
  \Description{}
\end{figure}

\subsection{What Limits Query Optimization}\label{sec:eval-planning}

Semi-join planning finishes in milliseconds using our algorithms, but it is only one component of the query optimization pipeline.
To understand the performance of the optimizer as a whole,
we time \texttt{EXPLAIN} on the
same synthetic queries and report the median of four runs in Figure~\ref{fig:explain-scaling}.

We first observe that the total optimization time is
 orders of magnitude slower than semi-join planning.
This indicates the bottleneck lies elsewhere.
Upon a closer look, we find that simpler transformations like predicate pushdown and heuristics-based join ordering (after the semi-join reduction phase) dominate
the overall optimization time.
Although these transformations are straightforward,
 they have not been optimized for the scale of our
 synthetic queries, and currently run in superlinear
 time.
Nevertheless, we still find that \sys{} speeds up
 end-to-end optimization by $22\times$ over RPT+
 and $35\times$ over stock DuckDB.
Under a one-minute budget, stock DuckDB
optimizes at most 500 relations and RPT+ at most 600, whereas \sys{} clears every size we
generate, taking 30.2\,s on the 1{,}000-relation query against 11.0 minutes for RPT+
and 17.6 minutes for stock DuckDB.
How can this happen, if semi-join planning accounts
 for little of the total time?
The answer is plan representation:
 both stock DuckDB and RPT+ rely on the (transitively closed) join graph
 to represent the query for join ordering.
In particular, when multiple relations join on the same attribute,
 DuckDB and RPT+ compute a clique over these relations.
The same expanded join graph is supplied to downstream passes,
 and the optimization time is amplified by the superlinear complexity
 of these passes.
In contrast, \sys{} uses the query {\em hypergraph}, and is
 therefore able to avoid the materialization of the cliques.
We supply a linear-sized graph over the original join clauses to downstream
 passes, which in turn run faster.

We take away two lessons from this experiment.
First, the query optimization time in current systems
 is bound by unoptimized components like predicate pushdown.
Until these components improve, the benefits of fast semi-join planning algorithms
 like $O_3$ only show up transitively in the form of simplified plan representation.
Second, traditional join ordering is inherently intractable,
 and it does not dominate optimization simply because systems fall back
 to heuristics for all but the smallest queries.
We believe the strong optimality guarantees of our algorithms, both in query optimization and execution, make them an attractive alternative to
heuristics-based join ordering for large queries.

\section{Conclusion and Future Work}\label{sec:conclusion}

Join tree optimization was the last quadratic step for instance-optimal joins to scale with the query size.
We remove this barrier with a linear-time optimization algorithm that produces the same
join tree as the quadratic-time LargestRoot algorithm of prior systems.
We introduce deepening and pruning algorithms
 to further optimize the join tree,
 as well as techniques to handle outer joins,
 which are ubiquitous in real-world queries.
Experiments show our algorithms optimize large queries
 orders of magnitude faster than
 two state-of-the-art baselines in both
 system-level and algorithm-level comparisons,
 without slowing down small queries.

This paper marks one of the first steps
 in the study of planning instance-optimal joins.
Our algorithm follows the {\em larger relation first} strategy, which has been shown to be effective.
Future work may consider optimizing for more exact cost models.
In particular, we are not aware of any focused research on cost estimation for semi-joins.
A natural next step after optimizing large queries is to execute them, and while current systems are designed for very large tables, they struggle when there are very {\em many} tables.
For example, we find recent factorized data structures~\cite{DBLP:journals/sigmod/OlteanuS16} to be promising for tractably representing the outputs of large queries.
Our planner may also guide the semi-join infrastructures of commercial systems,
 such as the bitmap filters of SQL Server~\cite{zhao_i_2026},
 and semi-join execution directly over compressed columnar storage.
On the theoretical side, follow-on work may attempt to remove the log factor from the deepening algorithm and generalize it to produce join trees for all $\alpha$-acyclic queries.
While the theory community has mainly focused on inner joins, outer joins are prevalent in practical workloads and deserve more attention.
Last but not least, building a publicly available benchmark suite of real-world large queries will provide guidance to future researchers.

\bibliographystyle{ACM-Reference-Format}
\bibliography{references}

\appendix
\newcommand{\seqcat}{\!\cdot\!}
\section{\texorpdfstring{MCS, LargestRoot and $O_3$}{MCS, LargestRoot and O3}}\label{App:Proofs}

In this technical appendix we offer a rigorous technical treatment of the MCS, $\mathrm{LargestRoot}$, and $O_3$ algorithms, providing detailed proofs of the theoretical claims made in the main paper.

\subsection{Maximum Cardinality Search}\label{sec:prelim-mcs}

The maximum cardinality search (MCS) algorithm (lines~\ref{line:init} to~\ref{line:end} of Algorithm~\ref{algo:o3}) generates a join tree from an input $\alpha$-acyclic hypergraph $H$. Depending on the initial order of the hyperedges of $H$ at line~\ref{line:init}, the algorithm may produce different valid join trees.

Given $\alpha$-acyclic hypergraph $H$, we will refer to a join tree $\tau$ produced by the MCS algorithm as an \textit{MCS tree} of $H$.

In what remains of this section we present the formal machinery with which we model the MCS algorithm and its variants $\mathrm{LargestRoot}$ and $O_3$.

 Given a hypergraph $H=(X,R)$ and sequence $\sigma = (h_1,\ldots, h_{|R_\sigma|})$ ordering a subset $R_\sigma \subseteq R$ of the hyperedges of $H$ we will let $\sigma_i = (h_1, \ldots, h_i)$ ($i \in [|R_\sigma|]$) denote the subsequence that is the prefix of $\sigma$ up to the $i$-th hyperedge. We will treat such a sequence $\sigma$ of hyperedges as an ordered set and apply standard set-theoretic operations and notation directly on the sequence when this interpretation is intuitive from context. We will denote by $\overline{R_\sigma}$ the complement of $R_\sigma$ in $R$. This is the set of hyperedges of $H$ that are not spanned by sequence $\sigma$ (i.e., $R\setminus \sigma$). Moreover, we will denote by $X_\sigma$ the subset of vertices $\bigcup_{h\in \sigma}h$ of $X$ appearing in the hyperedges of $\sigma$. We let $\overline{X_\sigma}$ denote the complement of $X_\sigma$ in $X$.

\begin{definition}[Graduation set]\label{def:graduationset}
    For each sequence $\sigma$ over the hyperedges of an $\alpha$-acyclic hypergraph $H = (X,R)$ we define function $\rho_\sigma:\overline{R_\sigma} \rightarrow \mathcal{P}(X_\sigma)$ from the hyperedges of $R$ not appearing in $\sigma$, to sets of vertices appearing in hyperedges of $\sigma$ where $\rho_\sigma(h) = h \cap X_\sigma$.
\end{definition}
We will refer to set $\rho_\sigma(h)$ as the \textit{$\sigma$-graduation set} of $h$ or simply the \textit{graduation set} of $h$ when sequence $\sigma$ is clear from context. We may also drop subscript $\sigma$ and simply write $\rho(h)$ when sequence $\sigma$ is clear from context.

 \begin{definition}[$\sigma$-Candidate]\label{def:candidate}
     Given a sequence $\sigma$ over the hyperedges of an $\alpha$-acyclic hypergraph $H = (X,R)$, hyperedge $h \in R \setminus \sigma$ is a \textit{$\sigma$-candidate} if $h = \arg \max_{f \in R\setminus \sigma} |\rho_\sigma(f)|$.
 \end{definition}
Here too we may simply refer to a hyperedge as a \textit{candidate} when sequence $\sigma$ is clear from context.
Put differently, Definition~\ref{def:candidate} states that a hyperedge is a $\sigma$-candidate if its $\sigma$-graduation set realizes the maximum cardinality.
Note that there may be many candidates given a sequence $\sigma$. Given two candidates $h_1$ and $h_2$ we say that $h_1$ and $h_2$ are \textit{distinct} if $\rho(h_1) \neq \rho(h_2)$.

The next definition makes explicit those sequences of hyperedges of an $\alpha$-acyclic hypergraph that correspond to the processing order of a valid MCS execution.
\begin{definition}[Partial MCS sequence]\label{def:partialMCS}
    Given an $\alpha$-acyclic hypergraph $H=(X,R)$, sequence $\sigma =(h_1, \ldots, h_{|R_\sigma|})$ ordering subset $R_\sigma \subseteq R$ of the hyperedges of $H$ is a \textit{partial MCS sequence} of $H$ if for each $i \in [|R_\sigma|]$, $h_i$ is a $\sigma_{i-1}$-candidate.
\end{definition}

Plainly, a sequence of hyperedges $\sigma$ is a partial MCS sequence if every hyperedge $h_i$ in the sequence realizes the maximum intersection with vertices appearing in prefix $\sigma_{i-1}$ among all hyperedges of $R$ not appearing in $\sigma_{i-1}$.
In other words, every hyperedge $h_i$ realizes the maximum cardinality among $\sigma_{i-1}$-graduation sets.
Such a hyperedge corresponds to any hyperedge in $\#marked[top]$ where $top$ is the highest index such that $\#marked[top]$ is non-empty at a given round of the MCS execution. In what follows we may refer to the subset $R_{\sigma'} \subseteq R$ of hyperedges of $\alpha$-acyclic hypergraph $H=(X,R)$ spanned by partial MCS sequence $\sigma'$ as the \textit{processed} hyperedges of $\sigma'$ and refer to set $\overline{R_{\sigma'}}$ as the set of \textit{unprocessed} hyperedges of $\sigma'$. Moreover, we will refer to set $X_{\sigma'}$ as the \textit{marked} vertices of $\sigma'$ and refer to set $\overline{X_{\sigma'}}$ as the \textit{unmarked} vertices of $\sigma'$. We may say that a vertex $x$ is \textit{marked at round $i$} of partial MCS sequence $\sigma' = (h_1, \ldots, h_{|R_{\sigma'}|})$ if $h_i$ ($i \in [|R_{\sigma'}|] $) is the earliest hyperedge of $\sigma'$ containing $x$.

We will call a sequence $\sigma$ over the hyperedges of an $\alpha$-acyclic hypergraph $H=(X,R)$ a \textit{complete} MCS sequence if $\sigma$ is a partial MCS sequence spanning over all hyperedges in $R$.
We will denote by $\Sigma_H$ the set of all complete MCS sequences of $H$.
Given a partial MCS sequence $\sigma'$ we will call complete MCS sequence $\sigma$ a \textit{completion} of $\sigma'$ if $\sigma'$ is a prefix of $\sigma$, i.e., $\sigma'= \sigma_i$ for some $i \in [|R|]$. In this case we write $\sigma' \sqsubseteq \sigma$.

Given partial MCS sequence $\sigma$ for $\alpha$-acyclic hypergraph $H$ we may appropriately specify the MCS parent-child relation on the hyperedges of $H$ as follows.

\begin{definition}\label{def:parentmap}
    Given partial MCS sequence $\sigma = (h_1, \ldots, h_m)$ for $\alpha$-acyclic hypergraph $H$ we define parent map $\parent_\sigma$ over the hyperedges of $H$ where $\parent_\sigma(h_1) = \emptyset$ and $\parent_\sigma(h_i) = h_{\ell_i}$ where index $\ell_i$ is given by
    $$\ell_i
:=
\max\{
j<i :
h_i\cap
\bigl(h_j\setminus X_{\sigma_{j-1}}\bigr)
\neq\emptyset
\}.$$

\end{definition}
In other words, $\ell_i$ is the index of the latest hyperedge before $h_i$ at which a vertex of $h_i$ appears for the first time in the sequence.
The following theorem, adapted from the original paper of Tarjan and Yannakakis introducing maximum cardinality search, yields a simpler, though nontrivial, characterization of the parent map defined in Definition~\ref{def:parentmap}.\footnote{Our notation differs significantly from that of the original paper to better suit our purposes. In the notation of the original paper, $\gamma(S)$ refers to the index $\ell_i$ of hyperedge $S$; $S \cap \{v|\beta(v) < i\}$ is the graduation set of $S$; and $R(i)$ is hyperedge $h_{\ell_i}$. }

\begin{theorem}[Theorem 5 in~\cite{TarjanMCS1984}]\label{Thm:Container}
    Let $\sigma = (h_1, \ldots, h_m)$ be a partial MCS sequence over an $\alpha$-acyclic hypergraph. Then $\rho_{\sigma}(h) \subseteq \parent_\sigma(h)$ and $\rho_{\sigma_{i-1}}(h_i) \subseteq \parent_\sigma(h_i)$ for $i \in [m]$.
\end{theorem}

In other words, for partial MCS sequence $\sigma= (h_1, \ldots, h_m)$, the parent $\parent_\sigma(h_i)$ of a processed hyperedge $h_i\in R_\sigma$ is the earliest hyperedge of $\sigma$ containing the $\sigma_{i-1}$-graduation set of $h_i$. For an unprocessed hyperedge $h \in \overline{R_\sigma}$, $\parent_\sigma(h)$ is the earliest hyperedge of $\sigma$ containing the $\sigma$-graduation set of $h$.

For any partial MCS sequence $\sigma$ we denote by $\tau_{\sigma}$ the tree $(\sigma,\allowbreak \parent_{\sigma})$. We will call $\tau_{\sigma}$ \textit{the partial MCS tree} of $\sigma$.
If $\sigma$ is a complete MCS sequence we will simply call $\tau_\sigma$ the \textit{MCS tree} of $\sigma$.

Using Theorem~\ref{Thm:Container}, we obtain the following structural property of
partial MCS trees by induction over the prefixes of $\sigma$.

\begin{observation}\label{Obs:PartialMCS}
Let $\sigma$ be a partial MCS sequence of $\alpha$-acyclic hypergraph $H$. Then graph $\tau_{\sigma} = (\sigma, \parent_{\sigma})$ is connected, acyclic and respects the running intersection property over hyperedges in $\sigma$.
\end{observation}
\begin{proof}
Write $\sigma=(h_1,\ldots,h_m)$.
Every non-root hyperedge $h_i$ is adjacent to an earlier hyperedge
$\parent_\sigma(h_i)=h_j$, for some $j<i$. Consequently,
$\tau_\sigma$ is connected and acyclic.

To see that the running intersection property holds we proceed by induction on the
prefixes of $\sigma$. The claim is trivial for
$\sigma_1$. Suppose that $\tau_{\sigma_{i-1}}$ satisfies the
running intersection property, and consider the addition of $h_i$.
Fix a vertex $x$. If $x\notin h_i$, then the hyperedges containing $x$
are unchanged. If $x\in h_i\setminus X_{\sigma_{i-1}}$, then $h_i$ is
the only hyperedge of $\sigma_i$ containing $x$. Finally, if
$x\in h_i\cap X_{\sigma_{i-1}}$, then
$x\in\parent_\sigma(h_i)$ since
$\rho_{\sigma_{i-1}}(h_i)\subseteq\parent_\sigma(h_i)$
by Theorem~\ref{Thm:Container}. Hence $h_i$ is attached to the connected
subtree of $\tau_{\sigma_{i-1}}$ induced by the hyperedges containing
$x$.
\end{proof}

The next two observations follow directly from the running intersection property and Definition~\ref{def:parentmap}.

\begin{observation}\label{Obs:FirstMarkedHighest}
Let $\tau_\sigma$ be an MCS tree, and let $z$ be a vertex of the hypergraph. If $h$ is the hyperedge at which $z$ is marked during the construction of $\tau_\sigma$, then $h$ is the hyperedge closest to the root of $\tau_\sigma$ among all hyperedges containing $z$.
\end{observation}
\begin{proof}
Since $h$ is the hyperedge at which $z$ is marked, no hyperedge preceding
$h$ in $\sigma$ contains $z$. Meanwhile, every proper ancestor of $h$ in
$\tau_\sigma$ precedes $h$ in $\sigma$, and hence does not contain $z$.

Suppose that some hyperedge $g$ containing $z$ were not a descendant of
$h$. Then the path from $h$ to $g$ would pass through a proper ancestor
of $h$. Since both $h$ and $g$ contain $z$, the
running intersection property would force every hyperedge on this path, in
particular some ancestor of $h$, to contain $z$, a contradiction.
\end{proof}

\begin{observation}\label{Obs:HighestAncestor}
Let $\tau_\sigma$ be a rooted join tree, and let $z$ be a vertex of the underlying
hypergraph. Then there is a unique hyperedge $h$ containing $z$ that is
closest to the root of $\tau_\sigma$, and every hyperedge containing $z$ is a
descendant of $h$ in $\tau_\sigma$.
\end{observation}
\begin{proof}
By the running intersection property, the hyperedges containing $z$ induce a
connected subtree of $\tau_\sigma$. Every non-empty connected subtree of a rooted
tree has a unique vertex $h$ of minimum depth. Moreover, every other vertex of that
subtree lies below $h$. Hence $h$ is the unique hyperedge containing $z$ that is
closest to the root, and every hyperedge containing $z$ is a descendant of $h$.
\end{proof}

By abuse of notation, for complete MCS sequence $\sigma$ and partial MCS sequence $\sigma'$ we will call tree $\tau_\sigma$ a \textit{completion} of $\tau_{\sigma'}$ if $\sigma'\sqsubseteq\sigma$. We let $\mathcal{T}_{\sigma'} = \{\tau_{\sigma} : \sigma \in \Sigma_H, \sigma'\sqsubseteq\sigma\}$ denote all completions of $\sigma'$.

\begin{lemma}[Candidate separation]\label{Lem:candidate_sep}
Let $\sigma'$ be a partial MCS sequence for $\alpha$-acyclic hypergraph $H$ and let hyperedge $h$ be a candidate of $\sigma'$.
Then,

\begin{enumerate}[label=\roman*.]
    \item\label{CanSepLemP1} For any unprocessed hyperedge $h'$ such that $\rho(h') \nsubseteq \rho(h)$, $h$ and $h'$ do not share an unmarked vertex.
    \item\label{CanSepLemP2} For any unprocessed hyperedge $h'$ such that $\rho(h') \nsubseteq \rho(h)$, $h$ and $h'$ are in different branches of $\tau$, for any $\tau \in \mathcal{T}_{\sigma'}$.
    \item\label{CanSepLemP3} For any unprocessed hyperedge $h'$ such that $|\rho(h')| < |\rho(h)|$, there does not exist a completion $\tau \in \mathcal{T}_{\sigma'}$ where $h'$ is an ancestor of $h$.
\end{enumerate}
\end{lemma}
\begin{proof}
    Since $\rho(h') \nsubseteq \rho(h)$ there exists a marked vertex $u \in h'$, $u \notin h$ marked at some hyperedge $f \in \sigma'$ earlier in the sequence and so $f$ exists on the current partial tree $\tau_{\sigma'}$. Likewise, there exists a marked vertex $v \in h$, $v \notin h'$ marked at hyperedge $g \in \sigma'$.
    Suppose for contradiction that $h$ and $h'$ do share an unmarked vertex $x$. Since $h$ is a candidate it may be picked in the current round. Picking $h$ would mark vertex $x$ and $h'$ would become a descendant of $h$ in the resulting completion $\tau$ by Observations~\ref{Obs:FirstMarkedHighest} and~\ref{Obs:HighestAncestor}. This contradicts RIP since the path in completion $\tau$ between $h'$ and $f$ must now go through $h$, which does not contain $u$. This proves Point~(\ref{CanSepLemP1}). \looseness=-1

    The previous argument also shows that $h'$ can never be a descendant of $h$ in any completion of $\tau_{\sigma'}$ since the path from $h'$ to $f$ would violate RIP with respect to $u$. Conversely, if $h$ were to become a descendant of $h'$ in completion $\tau$, then the path between $h$ and $g$ would contradict RIP with respect to vertex $v$. Therefore, $h$ and $h'$ will never enjoy an ancestor-descendant relation, proving Point~(\ref{CanSepLemP2}).

    To see Point~(\ref{CanSepLemP3}), notice that all marked vertices in $h$ exist on the current processed subtree $\tau_{\sigma'}$. Suppose for contradiction that $h$ is a descendant of $h'$ in some completion. Then any path from $h$ to a hyperedge in the processed subtree $\tau_{\sigma'}$ must go through $h'$. Since $|\rho(h')| < |\rho(h)|$, RIP would be violated for any vertex in $\rho(h)$ that is not in $\rho(h')$.
\end{proof}

Notice that hyperedge $h'$ in the above lemma may itself be a candidate and so in particular Lemma~\ref{Lem:candidate_sep} holds for all distinct candidates of a given partial MCS sequence.
Lemma~\ref{Lem:candidate_sep} thus implies a separation of the unprocessed
hyperedges of an MCS sequence with respect to its ``induced \textit{candidate classes}'' as formalized next.

Let $\sigma'$ be a partial MCS sequence of $\alpha$-acyclic hypergraph $H$, with set of unprocessed hyperedges $\overline{R_{\sigma'}}$.

We let
\[
\mathsf{Cand}_{\sigma'}
=
\left\{
h \in \overline{R_{\sigma'}} :
|\rho_{\sigma'}(h)| = \max_{g \in \overline{R_{\sigma'}}} |\rho_{\sigma'}(g)|
\right\}
\]
be the set of candidates of $\sigma'$ and
we partition $\mathsf{Cand}_{\sigma'}$ into classes
$C_1, \ldots, C_k$
according to their marked vertices (graduation sets), such that
\[
h, h' \in C_j
\Longleftrightarrow
\rho_{\sigma'}(h) = \rho_{\sigma'}(h').
\]
For a rooted tree $\tau$, we write
$a \preceq_\tau b$
to mean that $b$ is a descendant of $a$ in $\tau$, allowing $a = b$.
Next, we define for every $j \in [k]$ ($k$ is the number of distinct candidate classes of $\sigma'$) the set
\[
D_j :=
\left\{
g \in \overline{R_{\sigma'}} :
\exists \tau \in \mathcal{T}_{\sigma'},
\;
\exists h \in C_j
\text{ such that }
h \preceq_\tau g
\right\}.
\]
Set $D_j$ is the set of unprocessed hyperedges of $\sigma'$ that are descendants of some candidate in class $C_j$ in some completion $\tau \in \mathcal{T}_{\sigma'}$ of $\sigma'$.
We further define set
\[
D_0 :=
\left\{
g \in \overline{R_{\sigma'}} :
\exists \tau \in \mathcal{T}_{\sigma'},
\;
\forall j \in [k],
\;
\forall h \in C_j,
\;
h \npreceq_\tau g
\right\}.
\]
Set $D_0$ is the set of all unprocessed hyperedges $g$ of $\sigma'$ for which there exists some completion $\tau$ of $\tau_{\sigma'}$ where $g$ is a descendant of no candidate of $\sigma'$ in tree $\tau$.
We will refer to sets $D_0, D_1, \ldots, D_k$ as the \textit{blocks} of $\sigma'$. We may in particular refer to block $D_0$ as the residual block of $\sigma'$. We show in the next lemma that no unprocessed hyperedge can belong to two different blocks of $\sigma'$, that is, blocks $D_0, D_1, \ldots, D_k$ form a partition of $\overline{R_{\sigma'}}$.
\begin{lemma}[Block partition]
\label{lem:BlockPartition}
Let $\sigma'$ be a partial MCS sequence of $\alpha$-acyclic hypergraph $H$, and let
$C_1, \ldots, C_k$ be the candidate classes of $\sigma'$ inducing blocks
$D_0, D_1, \ldots, D_k$. Blocks $D_0, D_1, \ldots, D_k$
form a partition of $\overline{R_{\sigma'}}$.
\end{lemma}
\begin{proof}

    We show by induction over the parent-child relation (restricted to unprocessed hyperedges) of any arbitrarily chosen completion $\tau_{\sigma^1}$ of $\tau_{\sigma'}$ that the following inductive hypothesis holds. For each hyperedge $f$ in $\tau_{\sigma^1}$ that is unprocessed with respect to $\sigma'$, if $f$ is a descendant of some candidate $h$ in candidate class $C_j$ induced by $\sigma'$, then $f$ belongs exclusively to block $D_j$. Equivalently, if in $\tau_{\sigma^1}$ $f$ is a descendant of a candidate $h$ of $\sigma'$, then there cannot exist a completion $\tau_{\sigma^2}$ of $\tau_{\sigma'}$ where $f$ is a descendant of some distinct candidate $h'$ of $\sigma'$, or where $f$ is not a descendant of any candidate of $\sigma'$ (i.e., belonging to residual block $D_0$).

    For the base case, note that the inductive hypothesis holds for all candidates. A candidate cannot belong to residual block $D_0$ since it is a descendant of itself and a candidate cannot be a descendant of a distinct candidate by Point~(\ref{CanSepLemP2}) of Lemma~\ref{Lem:candidate_sep}.

    For the inductive step consider a hyperedge $f$ that is the child of hyperedge $h$ in $\tau_{\sigma^1}$, where $h$ is a descendant of some candidate $h'$ of $\sigma'$ and for which there does not exist a completion $\tau_{\sigma^2}$ of $\tau_{\sigma'}$ where $h$ is a descendant of some distinct candidate $h''$ of $\sigma'$, or where $h$ is not a descendant of any candidate of $\sigma'$. Note that since $f$ is the child of $h$ these two hyperedges must share a vertex $x$ that was unmarked with respect to $\sigma'$ since otherwise the parent pointer of $f$ could not have been redirected to $h$.
    Suppose for contradiction that there does exist a completion $\tau_{\sigma^2}$ of $\tau_{\sigma'}$ where $f$ is not a descendant of any candidate equivalent to $h'$. Note that by the induction hypothesis, $h$ is a descendant of some $h''$ equivalent to $h'$. Since $h$ cannot be a descendant of $f$ (otherwise $h''$ would be an ancestor of $f$), it must be the case that $f$ and $h$ are in different branches in $\tau_{\sigma^2}$. Consider the LCA $g$ of $f$ and $h$ in $\tau_{\sigma^2}$. Vertex $x$ must be contained in all hyperedges in the path $p_{fg}$ from $f$ to $g$ in $\tau_{\sigma^2}$ and on the path $p_{gh}$ from $g$ to $h$. No hyperedge on $p_{gh}$ lying closer to $g$ than $h''$ can be a non-candidate by Point~(\ref{CanSepLemP3}) of Lemma~\ref{Lem:candidate_sep} and no hyperedge on $p_{gh}$ lying closer to $g$ than $h'$ can be a candidate distinct from $h''$ by Point~(\ref{CanSepLemP2}) of Lemma~\ref{Lem:candidate_sep}. Meanwhile, hyperedge $g$ cannot be a candidate equivalent to $h''$ by assumption. Hyperedge $g$ must therefore be a processed hyperedge. Since $g$ must necessarily contain vertex $x$, this contradicts the assumption that $x$ is unmarked with respect to $\sigma'$.
    This concludes the inductive argument. \looseness=-1

    Since completion $\tau_{\sigma^1}$ in the above arguments was chosen arbitrarily, the argument shows that existence in some (non-residual) block $D_j$ of $D_1, \ldots, D_k$ implies exclusive existence in $D_j$. Since any unprocessed hyperedge of a partial MCS execution must belong to some block, this shows exclusive membership also for residual block $D_0$. \looseness=-1
\end{proof}

Lemma~\ref{lem:BlockPartition} above implies that every unprocessed hyperedge of a partial MCS sequence $\sigma'$ is forced,
in every MCS completion from $\sigma'$, either to lie below a candidate from a
unique candidate class $C_j$, or to lie below none of the candidates of $\sigma'$. It follows that for MCS sequence $\sigma'$ with candidate classes $C_1, \ldots, C_k$ we may equivalently define the blocks of $\sigma'$ as follows:
for every $j \in [k]$,
\[
D_j :=
\left\{
g \in \overline{R_{\sigma'}} :
\forall \tau \in \mathcal{T}_{\sigma'},
\;
\exists h \in C_j
\text{ such that }
h \preceq_\tau g
\right\}.
\]
Moreover,
\[
D_0 :=
\left\{
g \in \overline{R_{\sigma'}} :
\forall \tau \in \mathcal{T}_{\sigma'},
\;
\forall j \in [k],
\;
\forall h \in C_j,
\;
h \npreceq_\tau g
\right\}.
\]

Given the above characterization, the following corollary of Lemma~\ref{lem:BlockPartition} straightforwardly extends the separation observed among candidates in Lemma~\ref{Lem:candidate_sep} to hyperedges within blocks.

\begin{corollary}[Block independence]\label{cor:block}
    Let $\sigma'$ be a partial MCS sequence of $\alpha$-acyclic hypergraph $H$, and let $C_1, \ldots, C_k$ be the candidate classes of $\sigma'$ inducing block partition $D_0, D_1, \ldots, D_k$. For hyperedge $h$ in $D_i$ and hyperedge $f$ in $D_j$ ($i\neq j$),
    \begin{enumerate}[label=\roman*.]
    \item\label{blockCorP1} $h$ and $f$ do not share an unmarked vertex,
    \item\label{blockCorP2} $h$ and $f$ are in different branches of $\tau$, for any $\tau \in \mathcal{T}_{\sigma'}$.
\end{enumerate}
 \end{corollary}

The proof of Corollary~\ref{cor:block} follows almost identically the inductive step in the proof of Lemma~\ref{lem:BlockPartition} and is therefore omitted.

\subsection{LargestRoot}

In this subsection we formalize the characteristic properties of the $\mathrm{LargestRoot}$ algorithm within the MCS framework and identify sufficient conditions under which a complete MCS sequence produces the same join tree.

In the following, we assume that each relation has a unique size given by an injective function $\size\colon \R \to \mathbb{Z}^+$ over the relations of a hypergraph $H=(X,R)$.
We start with the following definition.

\begin{definition}[Leading candidate]
    Given a partial MCS sequence $\sigma'$ inducing candidate classes $C_1,\ldots, C_k$, candidate $h \in C_j$, $j\in [k]$ is a \textit{leading candidate} of $\sigma'$ if $\size(h) > \size(f)$ for all $f \in C_j$. Candidate $h$ is the \textit{globally leading candidate} if $\size(h) > \size(f)$ for all $f \in \mathsf{Cand}_{\sigma'}$.
\end{definition}

In other words, a candidate is a leading candidate if it is the largest hyperedge within its candidate class. The globally leading candidate is the largest hyperedge among all current candidates.

We may now formally describe the MCS sequence corresponding to a hypergraph's $\mathrm{LargestRoot}$ execution.

\begin{definition}\label{def:LargestRootSeq}
    A complete MCS sequence $\sigma = (h_1,  \ldots, h_{|R|})$ over $\alpha$-acyclic hypergraph $H=(X,R)$ is the $\mathrm{LargestRoot}$ sequence of $H$ if $h_i$ is the globally leading candidate of $\sigma_i$ for each $i \in [|R|]$.
\end{definition}

We remark that, although the $\mathrm{LargestRoot}$ algorithm takes as input the weighted join graph of a query hypergraph, an MCS execution satisfying the conditions of Definition~\ref{def:LargestRootSeq} faithfully emulates the $\mathrm{LargestRoot}$ tree construction when run directly on the hypergraph. Indeed, note that at any given round, MCS always picks a join graph edge of heaviest weight with one endpoint among the processed hyperedges and the other among the unprocessed.
The formal verification of this is left to the reader.
Figure~\ref{fig:lr-vs-o3} contrasts LargestRoot and $O_3$ on our running example.
Both build the same join tree of Figure~\ref{fig:sms_tree_8635} (bold edges),
and their orders differ only in swapping $V$ and $PT$.
LargestRoot materializes the join graph, where the six relations sharing $y$ alone form a clique of 15 edges,
whereas $O_3$ visits each attribute occurrence once, 10 in total, linear in the query size (Figure~\ref{fig:o3eg:exec}).
In general, $k$ relations sharing an attribute add $k$ to the query size but $k\cdot(k-1)/2$ edges to the join graph.

\begin{figure}[t]
  \centering
  \resizebox{0.8\linewidth}{!}{%
\begin{tikzpicture}[
    relnode/.style={draw,rounded corners=2pt,fill=white,inner sep=2.5pt,
                    align=center,font=\small},
    q/.style={draw,minimum width=0.62cm,minimum height=0.45cm,inner sep=1pt,font=\footnotesize},
    other/.style={draw=black!30,line width=0.5pt},
    tree/.style={draw=black,line width=1.2pt}]

  \node[relnode] (Users)  at (0,1.68)     {{\itshape Users}\\[-1pt]{\scriptsize 270k}};
  \node[relnode] (Posts2) at (1.5,1)      {{\itshape Posts-2}\\[-1pt]{\scriptsize 250k$+1$}};
  \node[relnode] (PHist)  at (1.5,-0.5)   {{\itshape PostHistory}\\[-1pt]{\scriptsize 850k}};
  \node[relnode] (Comm)   at (0,-1.32)    {{\itshape Comments}\\[-1pt]{\scriptsize 350k}};
  \node[relnode] (Badges) at (-1.49,-0.5) {{\itshape Badges}\\[-1pt]{\scriptsize 400k}};
  \node[relnode] (Posts1) at (-1.49,1)    {{\itshape Posts-1}\\[-1pt]{\scriptsize 250k}};
  \node[relnode] (Votes)  at (-2.75,1.68) {{\itshape Votes}\\[-1pt]{\scriptsize 90k}};
  \node[relnode] (PTypes) at (2.88,1.68)  {{\itshape PostTypes}\\[-1pt]{\scriptsize 7}};

  \draw[other] (Users)--(Posts2)  (Users)--(Comm)   (Users)--(Badges) (Users)--(Posts1)
               (Posts2)--(Comm)   (Posts2)--(Badges) (Posts2)--(Posts1)
               (Comm)--(Badges)   (Comm)--(Posts1)  (Badges)--(Posts1);
  \draw[tree] (PHist)--(Users)  (PHist)--(Posts2) (PHist)--(Comm)
              (PHist)--(Badges) (PHist)--(Posts1)
              (Posts1)--(Votes) (Posts2)--(PTypes);

  \node[anchor=east,font=\footnotesize] at (-2.3,-2.3) {LargestRoot};
  \foreach \r [count=\i from 0] in {PH,B,C,U,P2,P1}
    \node[q] at (-1.95+0.62*\i,-2.3) {$\r$};
  \node[q,red] at (-1.95+0.62*6,-2.3) {$V$};
  \node[q,red] at (-1.95+0.62*7,-2.3) {$PT$};
  \node[anchor=east,font=\footnotesize] at (-2.3,-2.85) {$O_3$};
  \foreach \r [count=\i from 0] in {PH,B,C,U,P2,P1}
    \node[q] at (-1.95+0.62*\i,-2.85) {$\r$};
  \node[q,red] at (-1.95+0.62*6,-2.85) {$PT$};
  \node[q,red] at (-1.95+0.62*7,-2.85) {$V$};
\end{tikzpicture}}
  \caption{LargestRoot vs.\ $O_3$ on SQLStorm \texttt{8635}, with the orders in which each adds relations to the join tree.}
  \label{fig:lr-vs-o3}
  \Description{}
\end{figure}

Given a partial MCS sequence $\sigma'$ over $\alpha$-acyclic hypergraph $H=(X,R)$ and a subset $D \subseteq R_{\sigma'}$ of the processed hyperedges of $\sigma'$ we let $\sigma'|_D$ denote the subsequence of $\sigma'$ restricted to hyperedges in $D$. \looseness=-1

\begin{observation}\label{obs:orderparent}
    Let $\sigma'$ be a partial MCS sequence of an $\alpha$-acyclic hypergraph inducing block partition $D_0 \,\dot\cup\, D_1 \,\dot\cup\, \cdots \,\dot\cup\, D_k$. For any two completions $\sigma^1$ and $\sigma^2$ of $\sigma'$ if subsequence $\sigma^1|_{D_j}=\sigma^2|_{D_j}$ for each $j \in [k]\cup \{0\}$ then $\tau_{\sigma^1} = \tau_{\sigma^2}$.
\end{observation}
\begin{proof}
    Consider an arbitrary hyperedge $f\in D_j$ of arbitrary block $D_j$. For $i = |\sigma'|$, the partial sequences coincide, $\sigma^1_{i}=\sigma^2_{i} = \sigma'$, so the parent pointers $\parent_{\sigma^1_{i}}(f)$ and $\parent_{\sigma^2_{i}}(f)$ trivially coincide. Next consider index $\gamma$ of $f$ in $\sigma^1$ and index $\lambda$ of $f$ in $\sigma^2$. Assuming $\sigma^1|_{D_j}=\sigma^2|_{D_j}$, note that the same hyperedges of $D_j$ appear (in the same order) between indices $i$ and $\gamma$ of $\sigma^1$ and between indices $i$ and $\lambda$ of $\sigma^2$. Since hyperedges outside $D_j$ do not share an unmarked vertex with $f$ at prefix $\sigma^1_{i}=\sigma^2_{i}$ by Corollary~\ref{cor:block}, any such hyperedges between indices $i$ and $\gamma$ of $\sigma^1$ ($i$ and $\lambda$ of $\sigma^2$) cannot be the earliest hyperedge containing the $\sigma^1_{\gamma-1}$-graduation set ($\sigma^2_{\lambda-1}$-graduation set) of $f$ (see Definition~\ref{def:parentmap} and Theorem~\ref{Thm:Container}). Therefore, since hyperedges of $D_j$ appear in the same order between indices $i$ and $\gamma$ of $\sigma^1$ and between indices $i$ and $\lambda$ of $\sigma^2$, $\parent_{\sigma^1}(f)$ and $\parent_{\sigma^2}(f)$ coincide on $f$.
\end{proof}

{\emergencystretch=1em For a partial MCS sequence $\sigma' = (h_1,\allowbreak \dots,\allowbreak h_{|\sigma'|})$ and a $\sigma'$-candidate $h$ we let $\sigma'\seqcat h =(h_1,\allowbreak \ldots,\allowbreak h_{|\sigma'|},\allowbreak h)$ be the partial MCS sequence where hyperedge $h$ is concatenated with $\sigma'$.\par}

For $\sigma' = (h_1, \dots, h_{|\sigma'|})$, let $\sigma'^{(+)} = (h_1,\allowbreak \ldots,\allowbreak h_{|\sigma'|},\allowbreak h_{|\sigma'|+1},\allowbreak \ldots,\allowbreak h_{|R|})$ be the completion of $\sigma'$ where for each $i \in \{|\sigma'|+1, \ldots, |R|\}$, $h_i$ is the globally leading candidate of $\sigma'^{(+)}_i$. We refer to sequence $\sigma'^{(+)}$ as the $\mathrm{LargestRoot}$ completion of $\sigma'$.

\begin{lemma}\label{lem:LRcomplEquiv}
    Let $\sigma'$ be a partial MCS sequence of an $\alpha$-acyclic hypergraph and $h$ a leading $\sigma'$-candidate. Then the $\mathrm{LargestRoot}$ completion of $\sigma'$ and the $\mathrm{LargestRoot}$ completion of $\sigma' \seqcat h$ produce the same join tree, i.e., $\tau_{\sigma'^{(+)}}= \tau_{\sigma'\seqcat h^{(+)}}$.
\end{lemma}
\begin{proof}

Let
$C_1,\ldots,C_k$
be the candidate classes of $\sigma'$, and let
$U_{\sigma'} = D_0 \,\dot\cup\, D_1 \,\dot\cup\, \cdots \,\dot\cup\, D_k$
be the corresponding block partition. For each $j\in[k]$, let
$h_j$
be the leading candidate of $C_j$.

We show that for each block $D_j$ of $\sigma'$ subsequences $\sigma'^{(+)}|_{D_j}$ and $\sigma'\seqcat h^{(+)}|_{D_j}$ are equal by induction on the size of each $\sigma'^{(+)}|_{D_j} = \sigma'\seqcat h^{(+)}|_{D_j}$. This proves $\tau_{\sigma'^{(+)}} = \tau_{\sigma'\seqcat h^{(+)}}$ by Observation~\ref{obs:orderparent}.

\textbf{Base case.}
Consider first the case where block $D_j$ of $\sigma'$ contains $h$. Then $h$ is necessarily the first hyperedge of $\sigma'\seqcat h^{(+)}|_{D_j}$. For sequence $\sigma'^{(+)}$
any hyperedges appearing between index $i = |\sigma'|$ and the index $\gamma$ of the first hyperedge of
$D_j$ in sequence $\sigma'^{(+)}$ lie outside $D_j$. Therefore by Corollary~\ref{cor:block}, these hyperedges
do not contain a vertex of a hyperedge in $D_j$ that is unmarked at $\sigma'^{(+)}_i$. Hyperedges of $\sigma'^{(+)}$ between indices $i$ and $\gamma$ therefore do not affect the $\sigma'^{(+)}_l$-graduation sets of any hyperedge in $D_j$ for $l \in \{i, \ldots, \gamma\}$. Since $h$ is the leading candidate of $D_j$ for sequence $ \sigma'^{(+)}_i$ it will be the globally leading candidate for $\sigma'^{(+)}_\gamma$.

Next we consider the case where $h \notin D_j$. Again, by Corollary~\ref{cor:block}, having processed $h$ or any hyperedge between index $i$ and the index $\lambda$ of the first hyperedge of $D_j$ in $\sigma'\seqcat h^{(+)}$ cannot affect the $\sigma'^{(+)}_l$-graduation sets of any hyperedge in $D_j$ for $l \in \{i, \ldots, \lambda\}$. Therefore the leading $\sigma'$-candidate of $D_j$ will be the first hyperedge in both $\sigma'^{(+)}|_{D_j}$ and $\sigma'\seqcat h^{(+)}|_{D_j}$.

\textbf{Inductive step.}
Assume inductively that the first $n-1$ hyperedges of $\sigma'^{(+)}|_{D_j}$
and
$\sigma'\seqcat h^{(+)}|_{D_j}$ are equal.

The argument is similar to the base case. Hyperedges of $\sigma'^{(+)}$ between indices $\gamma_{n-1}$ and $\gamma_{n}$ of the $(n-1)$-th and $n$-th hyperedges of $\sigma'^{(+)}|_{D_j}$ lie outside $D_j$ and therefore do not affect the $\sigma'^{(+)}_l$-graduation sets of any hyperedge in $D_j$ for $l \in \{\gamma_{n-1}, \ldots, \gamma_{n}\}$. The hyperedge of $D_j$ realizing maximum cardinality of its ${\sigma'}_{\gamma_{n-1}}^{(+)}$-graduation set (${\sigma'}\seqcat h^{(+)}_{\gamma_{n-1}}$-graduation set) will also be the hyperedge realizing maximum cardinality of its ${\sigma'}_{\gamma_{n}}^{(+)}$-graduation set (${\sigma'}\seqcat h^{(+)}_{\gamma_{n}}$-graduation set). Sequences ${\sigma'}^{(+)}|_{D_j}$ and ${\sigma'}\seqcat h^{(+)}|_{D_j}$ therefore coincide at index $n$.

By induction,
$\sigma'^{(+)}|_{D_j}=\sigma'\seqcat h^{(+)}|_{D_j}$.
Since $D_j$ was arbitrary, this proves the claim for every block.
\end{proof}

Finally, we are able to show the main proposition of this section.

For a partial MCS sequence $\sigma' = (h_1, \dots, h_{|\sigma'|})$ over $\alpha$-acyclic hypergraph $H$, we will call any sequence $\sigma'^{(*)} = (h_1,\allowbreak \ldots,\allowbreak h_{|\sigma'|},\allowbreak h_{|\sigma'|+1},\allowbreak \ldots,\allowbreak h_{|R|})$ a \textit{leading candidate completion} of $\sigma'$ if for each $i \in \{|\sigma'|+1, \ldots, |R|\}$, $h_i$ is a leading candidate of $\sigma'^{(*)}_i$.

\begin{proposition}
\label{prop:leadingCandidateConfluence}
Let $\mathcal{A}$ be an MCS algorithm that, at every round, processes a
leading candidate. Then $\mathcal{A}$ produces the same rooted join tree as
$\mathrm{LargestRoot}$.
\end{proposition}

\begin{proof}

We prove the following stronger statement by strong induction on the number
of unprocessed hyperedges.

\textbf{Inductive invariant.}
Let $\sigma'$ be any partial MCS sequence of $H$. Any leading candidate completion $\sigma'^{(*)}$ of $\sigma'$ produces the same join tree as the $\mathrm{LargestRoot}$ completion of $\sigma'$, i.e., $\tau_{\sigma'^{(+)}}= \tau_{\sigma'^{(*)}}$.

\textbf{Base case.} The statement is trivial when $|\overline{R_{\sigma'}}| \leq 1$.

\textbf{Inductive step.} Now suppose $|\overline{R_{\sigma'}}|=n>0$, and assume
the statement holds for every partial MCS sequence with fewer than $n$
unprocessed hyperedges. For an arbitrary leading candidate $h$ of $\sigma'$, $\tau_{\sigma'\seqcat h^{(+)}}= \tau_{\sigma'\seqcat h^{(*)}}$ by the induction hypothesis. Meanwhile, $\tau_{\sigma'^{(+)}}= \tau_{\sigma'\seqcat h^{(+)}}$ by Lemma~\ref{lem:LRcomplEquiv}. Since this holds for an arbitrary candidate $h$ of $\sigma'$ it follows that $\tau_{\sigma'^{(+)}}= \tau_{\sigma'^{(*)}}$ for any leading candidate completion of $\sigma'$.
\end{proof}

\subsection{\texorpdfstring{The $O_3$ Algorithm}{The O3 Algorithm}}

We combine Proposition~\ref{prop:leadingCandidateConfluence} and Lemma~\ref{lem:sfLeadCandSketch} from the main text to show the equivalence of the join tree produced by the $O_3$ algorithm and the $\mathrm{LargestRoot}$ join tree.

\begin{proposition}\label{O3LRequiv}
    Given $\alpha$-acyclic hypergraph $H$, the $O_3$ algorithm and the $\mathrm{LargestRoot}$ algorithm produce the same join tree.
\end{proposition}
\begin{proof}
    Follows directly from Proposition~\ref{prop:leadingCandidateConfluence} and Lemma~\ref{lem:sfLeadCandSketch}.
\end{proof}

\section{Implementation Details}\label{app:implementation}

As set out in Section~\ref{sec:intro}, our
scope is the $\alpha$-acyclic queries,
for which a join tree exists.
The size-first tree built by \sys{} is applicable to any instance-optimal join algorithm.
Instance-optimal join algorithms implemented with exact semi-joins along a join tree
guarantee the full reduction of all dangling tuples.
We choose to evaluate \sys{} with RPT+~\cite{qiao2026vldb} as the semi-join execution engine,
where the guarantee is not preserved because of the probabilistic nature of Bloom filters.
Our planner \sys{} can be applied unchanged to other semi-join execution engines.

\paragraph{Building the hypergraph}
A single walk over the parsed query collects every equality join condition
and maintains two union-find structures. The first merges column bindings across
\emph{all} equi-joins. Its classes are the vertices $\X$ of the query hypergraph, and
each relation's hyperedge is the set of classes it touches.
The second merges bindings only across joins that protect \emph{neither} side.
Its classes resolve the protection
of join-graph edges that carry no direct predicate, with unresolved pairs conservatively
blocked.
The same walk tallies the per-relation
exposure, protection, and absorption scores per Section~\ref{sec:outerjoins}, records
which relations carry a base-table filter, making them eligible as root candidates,
and collects primary-key--foreign-key pairs for Prune.
With near-constant-time union-find, hypergraph construction is
linear in the size of the plan.

\paragraph{$O_3$}
The MCS-style sweep in $O_3$ is realized with a bucket array of double-ended queues indexed by the
number of marked vertices.
Promoting a relation pushes it to the front of the next bucket.
The sweep repeatedly pops from the back of the highest non-empty bucket,
where live the active hyperedges with the most marked vertices.
The FIFO queues are sufficient for our purpose as discussed in Section~\ref{sec:sms}.
No priority queue is needed, and every operation is constant-time.
The vertex-to-relation mappings are sorted by
size once up front with radix sort in linear time, so the size-first tie-break emerges from bucket order alone.

\paragraph{Deepen and Prune}
Deepen keeps the relations eligible for reattachment in a binary max-heap under the
absorption-aware priority discussed in Section~\ref{sec:outerjoins}.
A popped relation is reattached beneath the most
recently placed relation sharing one of its join keys, found by scanning its vertices
for the maximum placement index. Children whose parent cannot absorb a filter are not enqueued.
Each relation enters and leaves the heap exactly once, giving the log-linear bound. Prune is
implemented as
a FIFO worklist over the current leaves that removes filter-less leaves joined to their
parent on a primary-key--foreign-key edge and cascades to leaves it newly exposes. \looseness=-1

\paragraph{Components and robustness}
A query whose join graph is disconnected, such as ones containing cross products, is planned per
connected component.
Each component receives its own root and its own pair of trees.
A component where every direction is protected does not allow any semi-join reduction
and is therefore skipped entirely. By Section~\ref{sec:outerjoins}, \sys{} returns empty trees in this case.

Cyclic queries are outside the scope of this paper.
However, our implementation gracefully handles cyclic queries, because the MCS-style sweep
never stalls, unlike GYO-style ear removal. It simply keeps selecting from the
highest bucket and returns a spanning tree of the join graph on any connected input.

\section{Differences in Forward Trees}\label{app:job1a}

\begin{figure}[ht]
\centering
\def\jobtreeht{104.9pt}%
\begin{subfigure}[b]{0.43\linewidth}
  \centering
  \resizebox{!}{\jobtreeht}{%
  \begin{tikzpicture}[
      relnode/.style={draw,rounded corners=2pt,fill=white,inner sep=2.5pt,
                      minimum height=20.1pt,align=center,font=\small},
      root/.style={relnode,line width=1pt},
      bf/.style={line width=1pt,draw=black}]

    \path (-1.119,-0.40) rectangle (2.451,3.40);

    \node[root]    (mc)  at (0,3)   {{\itshape movie\_companies}\\[-1pt]{\scriptsize 2.6M}};
    \node[relnode] (t)   at (0,2)   {{\itshape title}\\[-1pt]{\scriptsize 2.5M}};
    \node[relnode] (mi)  at (0,1)   {{\itshape movie\_info\_idx}\\[-1pt]{\scriptsize 1.4M}};
    \node[relnode] (it)  at (0,0)   {{\itshape info\_type}\\[-1pt]{\scriptsize 113}};
    \node[relnode] (ct)  at (1.5,2) {{\itshape company\_type}\\[-1pt]{\scriptsize 4}};

    \draw[bf] (it)--(mi);
    \draw[bf] (mi)--(t);
    \draw[bf] (t)--(mc);
    \draw[bf] (ct)--(mc);
  \end{tikzpicture}}
  \caption{Deepen + Leaf-Prune}\label{fig:job1a:esp-deep}
\end{subfigure}%
\begin{subfigure}[b]{0.57\linewidth}
  \centering
  \resizebox{!}{\jobtreeht}{%
  \begin{tikzpicture}[
      relnode/.style={draw,rounded corners=2pt,fill=white,inner sep=2.5pt,
                      minimum height=20.1pt,align=center,font=\small},
      root/.style={relnode,line width=1pt},
      dimnode/.style={relnode,draw=black!25,text=black!45},
      bf/.style={line width=1pt,draw=black},
      blocked/.style={dashed,draw=black!30,line width=0.8pt},
      keylbl/.style={font=\scriptsize\itshape,fill=white,inner sep=1pt}]

    \path (-1.804,-0.40) rectangle (3.001,3.40);

    \node[root]    (mc)  at (0,3)     {{\itshape movie\_companies}\\[-1pt]{\scriptsize 2.6M}};
    \node[relnode] (mi)  at (0,2)     {{\itshape movie\_info\_idx}\\[-1pt]{\scriptsize 1.4M}};
    \node[relnode] (it)  at (0,1)     {{\itshape info\_type}\\[-1pt]{\scriptsize 113}};
    \node[relnode] (ct)  at (2.05,2)  {{\itshape company\_type}\\[-1pt]{\scriptsize 4}};
    \node[dimnode] (t)   at (-1.45,2) {{\itshape title}\\[-1pt]{\scriptsize 2.5M}};

    \draw[bf] (it)--(mi);
    \draw[bf] (mi)--(mc);
    \draw[bf] (ct)--(mc);
    \draw[blocked] (t)--(mc);
  \end{tikzpicture}}
  \caption{LargestRoot$^+$}\label{fig:job1a:rpt-deep}
\end{subfigure}
\caption{Forward trees for JOB \texttt{1a} are given by the solid edges and
the black boxes. The backward tree, identical for both planners, is panel (b)
including the dashed edge and the gray box.}
\label{fig:job1a_trees}
\Description{}
\end{figure}
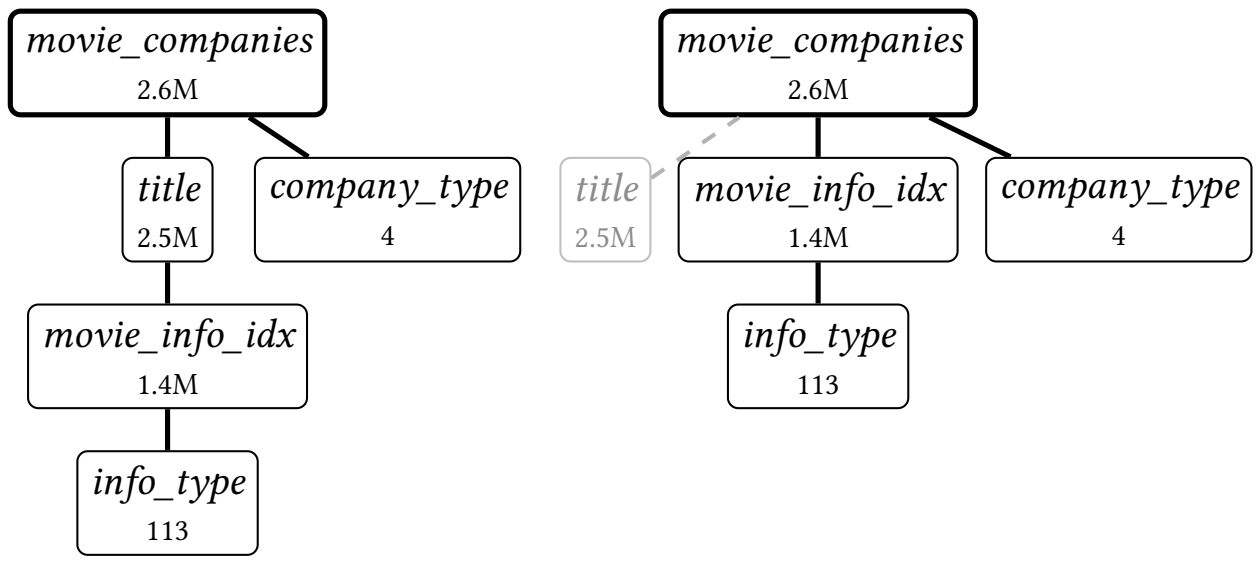

{\emergencystretch=2em
This appendix illustrates the difference between the forward trees
 of $\mathrm{LargestRoot}^+$ and ours discussed in Section~\ref{sec:eval-e2e}.
Figure~\ref{fig:job1a_trees} shows JOB query \texttt{1a},
 where both planners root their trees at \textit{movie\_companies}
 and agree on the backward tree.
Our deep tree keeps \textit{title} as an inner node, which Leaf-Pruning never removes.
In contrast, $\mathrm{LargestRoot}^+$ skips \textit{title},
 the second relation it reaches, because \textit{title}
 joins \textit{movie\_companies} on a PK/FK edge,
 carries no base-table filter,
 and its omission does not disconnect any other relation from the root.
The different forward trees affect the runtime only marginally:
 JOB \texttt{1a} takes 16.4\,ms with the trees of $\mathrm{LargestRoot}^+$
 and 15.3\,ms with ours, both roughly $2\times$ slower than stock DuckDB
 because of the overhead of the semi-join phase itself.\par}

\end{document}